\documentclass[english,10pt,aps,prx,twocolumn,amsmath,amssymb,floatfix,noeprint,letterpaper]{revtex4-2} 
\usepackage{graphicx}
\usepackage{physics}
\usepackage{xcolor}
\usepackage[normalem]{ulem} 
\usepackage{bm}
\usepackage{bbm}
\usepackage[colorlinks=true,citecolor=blue,linkcolor=blue,urlcolor=blue]{hyperref}

\usepackage{times}

\begin{document}

\title{Detouring Far from Criticality: A Shortcut to Scalable State Preparation in Rydberg Arrays}

\author{Qiang Miao}
  \affiliation{Duke Quantum Center, Duke University, Durham, North Carolina 27701, USA}

\date{September 2026}

\begin{abstract}

Efficient state preparation is a prerequisite for quantum simulation at scale. 
Adiabatic ramping from a simple state is widely used, but this route is slow by construction and scales poorly when it crosses a quantum phase transition.
Here we report an alternative that takes a long detour through control-parameter space, yet is fast and scalable.
The detour keeps the system far from criticality and its excitations local, so a mean-field approximation reduces the dynamics to a few-body problem. 
Optimal control, usually intractable for many-body systems, then becomes feasible and yields fast and robust control pulses.
We demonstrate this approach by preparing the N\'eel state and further quantum states with antiferromagnetic order on a Rydberg analog simulator.
In rings of up to 64 atoms, the N\'eel fidelity is limited mainly by readout error, and the order of the further states levels off as the size grows.
In contrast, the order falls sharply with size for a conventional sweep across the transition.
Moreover, the fast preparation leaves enough coherence time for subsequent evolution. After quenching the prepared N\'eel state into different phases, we observe distinct nonequilibrium dynamics that agree with theoretical predictions.
These results establish a practical route to large-scale quantum simulation.

\end{abstract}

\maketitle

\section{Introduction}\label{sec:intro}

Analog quantum simulators now operate with hundreds of qubits~\cite{bernien2017probing,zhang2017observation,ebadi2021-595,scholl2021-595,guo2024-630}.
This scale pays off only if a correspondingly large target state can be prepared within the coherence time, with enough time left for the physics of interest~\cite{manovitz2025-638,gonzalez-cuadra2025-642}.
With limited controls available, the standard method is an adiabatic sweep from a simple product state.
When the target lies in a different phase, the sweep must cross a quantum critical point, where the gap closes with increasing system size.
A sweep of finite duration then leaves a density of defects set by the Kibble-Zurek mechanism~\cite{Kibble1976-9,zurek1985-317,Zurek2005-95,Dziarmaga2005-95,polkovnikov2005-72,delCampo2014-29}, as observed on several platforms~\cite{keesling2019-568,king2022-18,king2023-617,zhang2025-135}.
Therefore, a faithful preparation requires a time that grows with the system size and can easily exceed the coherence window.

Several strategies have been developed to reduce this cost.
For example,
optimal control gives up adiabatic following and can approach the quantum speed limit~\cite{caneva2009-103}, but the pulse is designed by simulating the many-body dynamics repeatedly, which has restricted it to small systems~\cite{omran2019-365}.
Also, a weak bias that breaks the symmetry of the target order turns the transition into a crossover~\cite{rams2019-123}.
But the path still passes close to the critical point, where the state is strongly correlated, so the ramp has to remain adiabatic.

In this Letter we show that a large bias changes the problem qualitatively.
Instead of softening the transition, we take a long detour through control space that stays far from the critical line.
Along this detour the excitations are local and the many-body problem reduces to two coupled spins.
Optimal control thus becomes feasible at a cost independent of system size, and the pulse can be designed for speed or for robustness as the hardware requires.
Therefore, the long detour is in fact a shortcut.

We develop the idea for Rydberg atom arrays, where the bias is a local detuning that can be used to initialize product states for subsequent dynamics~\cite{chen2023-616,manovitz2025-638,chao2026-136,rava2025_12}.
The detour exploits the different topology of two phase diagrams.
Without the bias, the antiferromagnetic (AFM) phase is enclosed by a critical line.
With a staggered bias, the model maps onto a ferromagnetic (FM) Ising model in a longitudinal field, which has no transition.
The two planes intersect, so a path can leave the first, pass through the second, and return inside the ordered phase.
On QuEra's Aquila device~\cite{wurtz2023_06} we prepare the N\'eel state on one-dimensional (1D) rings of up to $64$ atoms and, within the resolution set by readout errors, find no dependence of its quality on size.
A subsequent adiabatic ramp inside the ordered phase yields AFM states with quantum fluctuations and order across the whole ring, while a sweep through the transition leaves domains only a few sites long.
As an application, we quench the prepared N\'eel state into both phases and observe the distinct dynamics of the signed order parameter.
The same construction prepares N\'eel and desired interface patterns on two-dimensional (2D) square lattices.

\begin{figure*}[t]
    \centering
    \includegraphics[width=\linewidth]{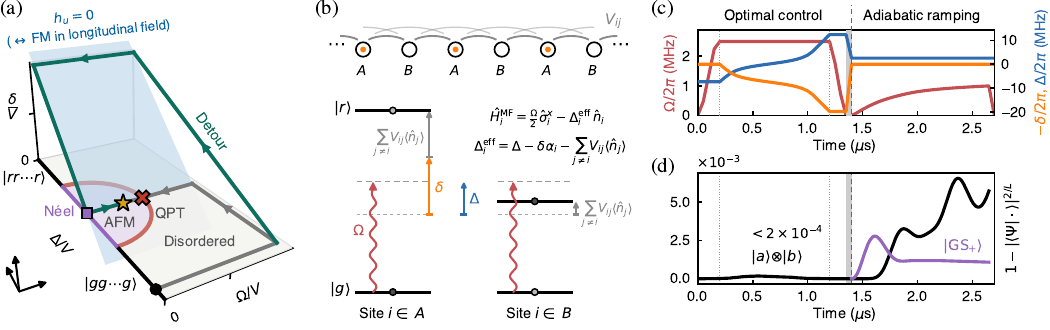}
    \caption{\textbf{Control space and the detour.}
(a) Control space of Eq.~\eqref{eq:ryd}; the arrows at the bottom left indicate the positive direction of each axis.
In the symmetric plane ($\delta=0$, gray) the AFM region (purple) is enclosed by a critical line (red).
The staggered plane ($h_u=0$, blue) maps onto an FM Ising model in a longitudinal field.
The detour (green path) starts from $|gg\cdots g\rangle$, leaves the symmetric plane in the disordered region, and returns to it at the N\'eel point (square; $\Omega=0$, $\Delta=\Delta^*$).
The target (star) is then reached by ramping up $\Omega$ within the same phase.
In contrast, the conventional sweep (gray path) must pass through the quantum phase transition (QPT) at the red cross.
(b) Sublattices and mean-field picture: the local detuning $\delta$ acts on sublattice $A$ (orange dots), and each atom sees a detuning shifted by the Rydberg populations of the others.
(c) Programmed waveforms for $L=16$: $\Omega$ (red, left axis), $\Delta$ (blue) and $-\delta$ (orange, right axis).
The detour pulse, designed by optimal control, is followed by the adiabatic ramp of $\Omega$.
Dotted lines separate the three stages of the detour pulse; in the shaded interval, $\Omega=0$ and the detunings are reset.
(d) Infidelity per atom, $1-|\langle\Psi(t)|\cdot\rangle|^{2/L}$, with respect to a reference state.
The exact state $|\Psi(t)\rangle$ evolves under the waveforms of panel (c).
The reference state is the two-spin state $|a(t)\rangle\otimes|b(t)\rangle$ (black) simulated with the mean-field Hamiltonian~\eqref{eq:mf} or the instantaneous symmetry-broken ground state $|\mathrm{GS}_+\rangle$ (purple).
}
    \label{fig:setup}
\end{figure*}

\section{Model}\label{sec:model}

We consider Rydberg atoms on a lattice.
Each atom has a ground state $|g\rangle$ and a Rydberg state $|r\rangle$, and the atom array is described by ($\hbar=1$)~\cite{browaeys2020-16,bernien2017probing}
\begin{equation}\label{eq:ryd}
	\hat{H}(t)=\frac{\Omega(t)}{2}\sum_i \hat{\sigma}^x_i-\sum_i \Delta_i(t)\,\hat{n}_i+\sum_{i<j}V_{ij}\,\hat{n}_i \hat{n}_j ,
\end{equation}
where $\hat{n}_i=|r_i\rangle\langle r_i|$ and $\hat{\sigma}^x_i=|g_i\rangle\langle r_i|+\mathrm{H.c.}$
Here $\Omega$ is the Rabi frequency of the drive and $\Delta_i$ is its detuning on site $i$.
The atoms interact through $V_{ij}=C_6/|\bm{x}_i - \bm{x}_j|^6$, with $C_6$ the van der Waals coefficient of the Rydberg state and $\bm{x}_i$ the position of atom $i$.
We write $V=C_6/a^6$ for the nearest-neighbor interaction, where $a$ is the lattice spacing.
The detuning has a global part and a site-dependent part~\cite{labuhn2014-90,wurtz2023_06,manovitz2025-638},
\begin{equation}\label{eq:detuning}
	\Delta_i(t)=\Delta(t)-\delta(t)\,\alpha_i,
\end{equation}
where the pattern $\alpha_i\in[0,1]$ is fixed during the evolution.

We make two choices in this generic model.
First, we divide the lattice into two sublattices $A$ and $B$, such that nearest neighbors belong to different sublattices: the odd and even sites of a 1D ring, or the 
checkerboard pattern on a 2D square lattice.
Second, we set $\alpha_i=1$ on sublattice $A$ and $\alpha_i=0$ on sublattice $B$.
The controls are therefore three global waveforms, $\Omega(t)$, $\Delta(t)$, and $\delta(t)$.

With $\hat{n}_i=(1+\hat{\sigma}^z_i)/2$, Eq.~\eqref{eq:ryd} becomes, up to a constant, an AFM Ising model in a transverse and a longitudinal field,
\begin{equation}\label{eq:ising}
	\hat{H}=\sum_{i<j}\frac{V_{ij}}{4}\,\hat{\sigma}^z_i\hat{\sigma}^z_j + \frac{\Omega}{2}\sum_i\hat{\sigma}^x_i - \sum_i h_i\,\hat{\sigma}^z_i ,
\end{equation}
with $h_i=(\Delta_i-\Delta^*)/2$.
The compensation detuning $\Delta^*=\sum_{j\neq i}V_{ij}/2$ is the value at which the longitudinal field vanishes.
With our choice of $\alpha_i$, the field splits as $h_i=h_u+s_i h_s$ into a uniform part $h_u=(\Delta-\Delta^*-\delta/2)/2$ and a staggered part $h_s=\delta/4$, where $s_i=-1$ on $A$ and $s_i=+1$ on $B$.

The resulting phase diagram in the three-dimensional control space $(\Omega,\Delta,\delta)$ has two planes of interest [Fig.~\ref{fig:setup}(a)].
(i) In the \emph{symmetric plane}, $\delta=0$, the two sublattices are equivalent and the model has an AFM-ordered region bounded by a critical line~\cite{ovchinnikov2003-68,fendley2004-69,samajdar2020-124}.
On the axis $\Delta=\Delta^*$, the transition at the critical point $\Omega_c$ is of Ising type.
The $1/r^6$ interaction tail lowers $\Omega_c$ from its nearest-neighbor value ($V/2$ on a ring~\cite{pfeuty1970-57} and $\simeq 1.5\,V$ on a square lattice~\cite{blote2002-66}). 
Within this plane, any path connecting the disordered and ordered regions must cross the critical line.
(ii) In the \emph{staggered plane}, $h_u=0$, flipping the $B$-site spins with $\prod_{j\in B}\hat{\sigma}^x_j$ turns the staggered field into a uniform longitudinal field of magnitude $h_s$ and makes the couplings between the two sublattices ferromagnetic.
The couplings within each sublattice remain AFM but are subleading. 
Such an FM Ising model in a longitudinal field has no transition: the paramagnet and the polarized state (the N\'eel state in the original frame) are connected by a crossover.

\begin{figure*}[t]
    \centering
    \includegraphics[width=\linewidth]{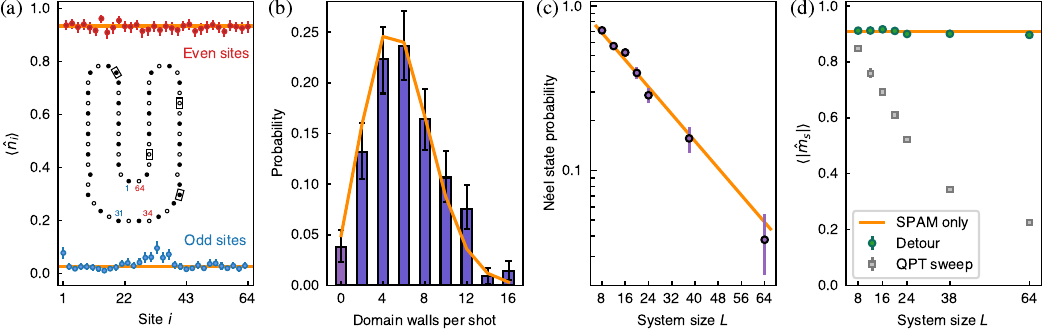}
    \caption{\textbf{N\'eel state preparation.}
(a) Rydberg density $\langle\hat n_i\rangle$ on the $L=64$ ring, for even (red) and odd (blue) sites.
Inset: layout of the folded ring with one measured shot. Filled (open) circles are atoms recorded in $|r\rangle$ ($|g\rangle$), and boxes mark the domains.
(b) Distribution of the number of domain walls per shot for $L=64$. The line is Eq.~\eqref{eq:dw} with $p=(\varepsilon_g+\varepsilon_r)/2$.
(c) Probability of recording the N\'eel configuration without error, compared with $[(1-\varepsilon_r)(1-\varepsilon_g)]^{L/2}$.
(d) Staggered magnetization $\langle|\hat m_s|\rangle$ after the detour pulse and after the QPT sweep, compared with $1-\varepsilon_r-\varepsilon_g$.
Orange lines in all panels show the ideal N\'eel state with SPAM errors only, using the mean calibrated values $\varepsilon_g=0.026$ and $\varepsilon_r=0.066$.
Only shots with a fully loaded array are used.
Error bars are $95\%$ confidence intervals from $1000$ bootstrap resamples.}
    \label{fig:neel}
\end{figure*}

\textit{The detour}---A Rydberg array is typically initialized with all atoms in $|g\rangle$, which is the ground state deep in the disordered region of the symmetric plane. 
To reach the ordered phase without crossing the critical line, we design a detour via the staggered plane [Fig.~\ref{fig:setup}(a)]. 
First, $\Omega$ is raised at a large negative $\Delta$ (stage 1), which keeps the system in the disordered region. 
Then $\delta$ is switched on and increased together with $\Delta$ by equal amounts (stage 2), which takes the Hamiltonian out of the symmetric plane and onto the staggered plane. 
The detuning $\Delta-\delta$ on sublattice $A$ does not change and its atoms stay close to $|g\rangle$, while the atoms on sublattice $B$ are driven toward $|r\rangle$ by their rising detuning $\Delta$. 
Finally, $\Omega$ is reduced to zero (stage 3). The Hamiltonian is then diagonal in the occupation basis, so $\delta$ can be switched off and $\Delta$ set to $\Delta^*$ without changing any population, which returns the Hamiltonian to the symmetric plane.
Along the detour, the staggered field selects one of the two N\'eel patterns, and the order builds up through a crossover.

The path is long in control space, but in return it has two useful properties.
(i) The Hamiltonian stays far from the critical line, so its gap remains large and the ground state can be followed adiabatically in a time independent of system size.
(ii) More importantly, the excitations created along the detour are local: to leading order they stay on single atoms and remain uncorrelated.
The atoms on sublattice $A$ are kept far off resonance throughout, so they stay pinned near $|g\rangle$.
The $B$ atoms are pinned in stages 1 and 3 as well, and excitations are costly and barely interact.
In stage 2 the $B$ atoms are driven from near $|g\rangle$ to near $|r\rangle$, but remain off resonance with their pinned $A$ neighbors and interact only weakly with other $B$ atoms through the $1/r^6$ tail.
The driven $B$ atoms are thus effectively isolated, even away from the instantaneous ground state.
This goes beyond adiabatic following and permits \textit{optimal control}, to which we turn next.

\textit{Mean-field reduction and optimal control}---Because the excitations are local, we describe the state by a product state that is uniform on each sublattice,
$|\Psi(t)\rangle\approx\bigotimes_{i\in A}|a(t)\rangle\bigotimes_{i\in B}|b(t)\rangle$.
Each atom then evolves under the mean-field Hamiltonian
\begin{equation}\label{eq:mf}
	\hat{H}^{\mathrm{MF}}_i = \frac{\Omega}{2}\hat{\sigma}^x_i-\Delta_i^{\mathrm{eff}}\,\hat{n}_i ,
\end{equation}
with $\Delta_i^{\mathrm{eff}} = \Delta_i - \sum_{j\neq i} V_{ij} \langle\hat{n}_j \rangle$: the Rydberg level of atom $i$ is effectively lifted by the Rydberg populations of the other atoms, as Fig.~\ref{fig:setup}(b) shows.
For equivalent sites, only two effective detunings appear,
\begin{equation}\label{eq:mf2}
\begin{aligned}
	\Delta_{i\in A}^{\mathrm{eff}}&=\Delta-\delta-\mathcal{V}_{\mathrm{intra}}\,n_A-\mathcal{V}_{\mathrm{inter}}\,n_B,\\
	\Delta_{i\in B}^{\mathrm{eff}}&=\Delta-\mathcal{V}_{\mathrm{inter}}\,n_A-\mathcal{V}_{\mathrm{intra}}\,n_B,
\end{aligned}
\end{equation}
where $n_A=\langle a|\hat{n}|a\rangle$ and $n_B=\langle b|\hat{n}|b\rangle$ are the Rydberg populations of the two sublattices.
The lattice sums $\mathcal{V}_{\mathrm{intra}}$ and $\mathcal{V}_{\mathrm{inter}}$ collect the interactions of an atom with its own sublattice and with the other one, respectively. 
Thus, the many-body problem reduces to two coupled spins, which reproduce the exact gap along the detour (see End Matter).

Optimal control~\cite{koch2022-9,doria2011-106} treats the waveforms as free parameters and adjusts them to optimize a performance measure, evaluated by simulating the dynamics.
One can obtain a fast pulse by maximizing the fidelity with the target state in the ideal case, or a pulse robust against specific hardware imperfections by including trajectories with control errors.
The price of such pulse design is that the dynamics must be simulated many times.
In contrast, an adiabatic ramp needs only low-energy information such as the gap, which away from criticality can be obtained from small systems.
But it must keep the state close to the instantaneous ground state at all times, so a small final error requires a slow ramp.

We combine these two methods in sequence [Fig.~\ref{fig:setup}(c)].
On the detour to the N\'eel point, where the two-spin model enables optimal control for large systems, we optimize the waveforms under the hardware constraints.
Under the resulting pulse, the exact dynamics is nearly indistinguishable from that of the two-spin model [Fig.~\ref{fig:setup}(d)].
From the N\'eel state we switch to an adiabatic ramp of $\Omega$ in the symmetric plane, which takes the system to a general ordered state while the gap stays open~\footnote{The two-spin model remains accurate at the start of this ramp, up to $\Omega\approx0.24\,V$ on the ring, and loses accuracy as the transition is approached.}.
As shown below, this composite \emph{detour protocol} produces long-range order in large systems, which is out of reach for a sweep across the transition.

\begin{figure*}
    \centering
    \includegraphics[width=\linewidth]{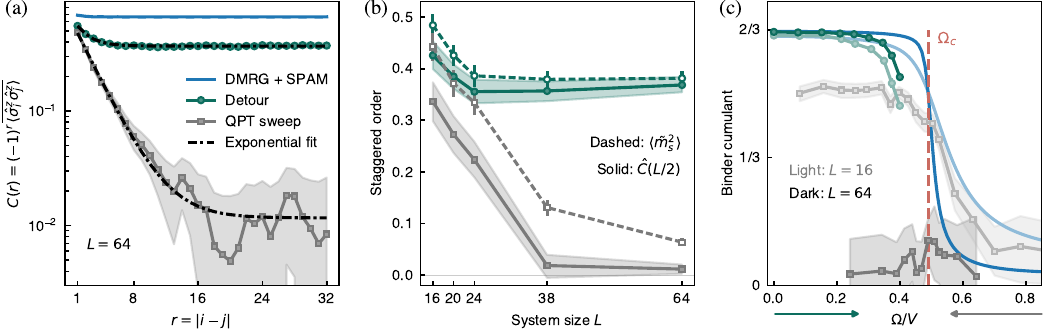}
    \caption{\textbf{AFM ordered states prepared by the detour protocol versus the QPT sweep.}
(a) Staggered correlator $C(r)$ at $\Omega\approx0.37\,V$ for $L=64$. 
The blue line is the DMRG ground state with SPAM errors applied; symbols are device data; dash-dotted lines are fits to $A\,\mathrm{e}^{-r/\xi}+c$. 
The fitted constant $c$ is at the level of the statistical uncertainty for the QPT sweep. 
Because of the finite time grid of the device, the QPT sweep data are shown at $\Omega\approx0.39\,V$; the neighboring stop at $\Omega\approx0.34\,V$ behaves similarly (not shown).
(b) Size dependence of the staggered order at $\Omega\approx0.37\,V$. 
Solid lines with filled symbols are the fitted value $\hat{C}(L/2)$ at the longest distance; dashed lines with open symbols are the pair-averaged correlation $\langle\tilde m_s^2\rangle$. 
As in panel (a), the $L=64$ QPT sweep point is at $\Omega\approx0.39\,V$.
(c) Binder cumulant against $\Omega$ for $L=16$ (light) and $L=64$ (dark).
Blue lines are DMRG with SPAM errors applied to first order in $1/L$; the dashed vertical line marks $\Omega_c\approx0.49\,V$.
Arrows below the $x$-axis indicate the direction in which $\Omega$ is ramped in each protocol.
Only shots with a fully loaded array are used.
Error bars and shaded bands are $95\%$ confidence intervals from $1000$ bootstrap resamples.}
    \label{fig:order}
\end{figure*}

\section{Results}

We test the protocol on QuEra's Aquila device~\cite{wurtz2023_06}, where each neutral $^{87}$Rb atom encodes a qubit in its ground state 5S$_{1/2}$ and Rydberg state 70S$_{1/2}$.
All atoms are driven globally on a two-photon transition, with a Rabi frequency up to $\Omega_{\max}/2\pi=2.5$\,MHz and a detuning $\Delta/2\pi$ within $\pm19.9$\,MHz.
The local detuning, $\delta/2\pi\in[0,19.9]$\,MHz, is produced by additional off-resonant beams through the ac Stark shift~\cite{labuhn2014-90}.
For the 1D demonstrations, we use rings of $L=8$ to $64$ atoms with nearest-neighbor spacing $a=8.375\,\mu$m, giving $V=\Omega_{\max}$.
The atoms lie on a circle for $L\le24$, and the longer rings are folded to fit the available area of $75\,\mu\mathrm{m}\times128\,\mu\mathrm{m}$.
In the folded rings, next-nearest neighbors stay at least $1.88\,a$ apart, and the local compensation detuning varies across sites by less than $1.1\%$.
A 2D demonstration on square lattices is described in the End Matter.

We denote the state-preparation-and-measurement (SPAM) errors by $\varepsilon_g$ ($\varepsilon_r$), the probability that an isolated atom nominally prepared in $|g\rangle$ ($|r\rangle$) is recorded in the other state.
Independent calibrations give $\varepsilon_g$ between $0.016$ and $0.035$ and $\varepsilon_r$ between $0.057$ and $0.074$; both vary with the array layout and between device calibrations.
Readout errors are expected to dominate~\cite{wurtz2023_06}, and the calibration cannot separate them from preparation errors, so we treat the SPAM errors as readout errors only.

\textit{N\'eel state}---We first stop the protocol at the N\'eel point, where the detour pulse ideally yields the configuration $|grgr\cdots\rangle$.
Figure~\ref{fig:neel}(a) shows the Rydberg density $\langle\hat{n}_i\rangle$ on the $L=64$ ring.
The densities on the two sublattices are well separated and lie on the values expected from SPAM errors alone, $\varepsilon_g$ and $1-\varepsilon_r$ (orange lines, using the mean calibrated values $\varepsilon_g=0.026$ and $\varepsilon_r=0.066$).
The density deviates from the line on odd sites $29$ to $37$ and on site $1$, all in the lower part of the array, which we attribute to a misalignment of the local-detuning pattern.

In single shots, the on-site errors appear as domain walls, as depicted in the inset of Fig.~\ref{fig:neel}(a).
If each site is flipped independently with probability $p$, the probability of finding $2k$ walls on the ring is
\begin{equation}\label{eq:dw}
	P_{2k}=\frac{L}{k}\sum_{m=k}^{L-k}\binom{m-1}{k-1}\binom{L-m-1}{k-1}\,p^{m}(1-p)^{L-m}
\end{equation}
for $k\geq1$.
Figure~\ref{fig:neel}(b) shows the measured distribution of the number of domain walls per shot, which agrees with Eq.~\eqref{eq:dw} with the simplification $p=(\varepsilon_g+\varepsilon_r)/2$.
Its first entry, the probability of recording no error at all, decreases with $L$ as $[(1-\varepsilon_r)(1-\varepsilon_g)]^{L/2}$ [Fig.~\ref{fig:neel}(c)].
The site-averaged connected correlations $\langle\hat n_i\hat n_{i+r}\rangle-\langle\hat n_i\rangle\langle\hat n_{i+r}\rangle$ stay within $\pm 2\times10^{-3}$ for all distances $r$ and all ring sizes, which further supports that the on-site errors are independent.

Figure~\ref{fig:neel}(d) compares the staggered magnetization $\langle|\hat m_s|\rangle$, with $\hat m_s=L^{-1}\sum_i(-1)^i\hat\sigma^z_i$, for states prepared by (i) the detour pulse and (ii) the standard sweep across the quantum phase transition (QPT).
In the QPT sweep, we keep the adiabaticity parameter constant along the path for each $L$ and choose a total time of $4\,\mu$s to improve the final order.
Even so, its staggered magnetization falls from $0.85$ at $L=8$ to $0.22$ at $L=64$.
In contrast, the detour (taking $1.4\,\mu$s) stays at $1-\varepsilon_r-\varepsilon_g\approx0.91$ for every $L$.
Within the resolution set by SPAM errors, the state prepared by the detour pulse is therefore the N\'eel state, independently of $L$.

\textit{AFM ordered states}---We continue the detour protocol from the N\'eel state and adiabatically increase $\Omega$ to a value below the critical point $\Omega_c$, which gives AFM ordered states with quantum fluctuations.
For comparison, we also track the QPT sweep, where $\Omega$ is ramped down from the disordered phase.

Figure~\ref{fig:order}(a) compares the site-averaged staggered correlator $C(r)=(-1)^r\,\overline{\langle\hat\sigma^z_i\hat\sigma^z_{i+r}\rangle}$ for the two protocols at $L=64$.
In the detour protocol, there is a plateau of $C(r)$ and hence persistent order across the whole ring.
We fit the data taken at $\Omega\approx0.37\,V$ to $A\,\mathrm{e}^{-r/\xi}+c$ and obtain the long-distance value $\hat{C}(L/2)\approx0.37$.
In contrast, the QPT sweep leaves ordered domains only a few sites long ($\xi\approx3$), and the correlator decays exponentially to a floor at the level of its statistical uncertainty ($\sim10^{-2}$).
This is expected after such a finite-rate crossing of the critical point~\cite{Zurek2005-95,keesling2019-568}.
Figure~\ref{fig:order}(a) also includes the ground-state value from the density-matrix renormalization group (DMRG)~\cite{white1992-69,schollwock2011-326} using ITensor~\cite{fishman2022-4}, with SPAM errors applied.
The plateau of the detour protocol lies below it, which we attribute to decoherence accumulated during the ramp.

Figure~\ref{fig:order}(b) compares how the staggered order depends on size for the two protocols.
For the detour protocol, the long-distance value $\hat C(L/2)$ decreases at small $L$ and then levels off for $L\geq24$.
In contrast, for the QPT sweep it falls rapidly as $L$ grows, since the sweep cannot remain adiabatic within the coherence time.
The estimator $\langle\tilde m_s^2\rangle=\frac{1}{L(L-1)}\sum_{i\neq j}(-1)^{i+j}\langle\hat\sigma^z_i\hat\sigma^z_j\rangle$ shows the same dependence, with an additional short-distance contribution of order $1/L$.

We next compare the two protocols as a function of $\Omega$.
The Binder cumulant~\cite{binder1981-43,binder1981-47} $U=1-\langle\hat m_s^4\rangle/(3\langle\hat m_s^2\rangle^2)$ in the ground state is a sharp phase indicator for $L\to\infty$: it is $2/3$ in the ordered phase and $0$ in the disordered phase.
As shown in Fig.~\ref{fig:order}(c), the QPT sweep follows the DMRG prediction in the disordered phase, but after crossing $\Omega_c$ it stays well below $2/3$ for $L=16$ and near zero for $L=64$.
The detour protocol, which stays inside the ordered phase, follows the prediction up to $\Omega\approx0.3\,V$ for both sizes.
It falls below the prediction closer to $\Omega_c$, where the closing gap makes the adiabatic ramp much longer and the state more sensitive to noise.

\begin{figure}
    \centering
    \includegraphics[width=1.0\linewidth]{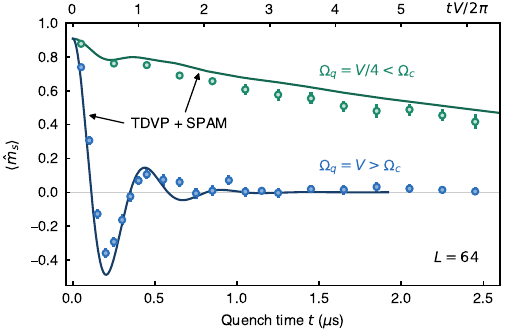}
    \caption{\textbf{Quench dynamics of the N\'eel state on the $L=64$ ring.}
Signed staggered magnetization $\langle\hat m_s\rangle$ after a quench to $\Omega_q=V/4$ (inside the ordered phase) and to $\Omega_q=V$ (in the disordered phase) at $\Delta=\Delta^*$ and $\delta=0$.
Circles are device data; lines are TDVP simulations with SPAM errors applied.
The upper $x$-axis gives the quench time in units of the interaction period $2\pi/V=0.4\,\mu$s.
Only shots with a fully loaded array are used.
Error bars are $95\%$ confidence intervals from $1000$ bootstrap resamples.}
    \label{fig:dynamics}
\end{figure}

\textit{Quench dynamics}---The detour enables a high-fidelity, large-scale state preparation while taking only a fraction of the available coherence time. This leaves room for dynamics after the preparation.
As an application, we prepare the N\'eel state and then quench it at $\Delta=\Delta^*$ and $\delta=0$: $\Omega$ is switched from zero to a value $\Omega_q$ and held for a time $t$.
Since the detour pulse deterministically selects one of the two N\'eel patterns, the signed staggered magnetization $\langle\hat{m}_s\rangle$ is a meaningful observable of the dynamics.

Figure~\ref{fig:dynamics} shows two quenches into different phases on the $L=64$ ring.
For $\Omega_q=V/4$, inside the ordered phase, $\langle\hat m_s\rangle$ drops in a short transient and then decays slowly without changing sign.
For $\Omega_q=V$, in the disordered phase, it reverses sign within a quarter of the interaction period $2\pi/V$ and relaxes to zero through damped oscillations.
All these features agree with simulations using the time-dependent variational principle (TDVP)~\cite{haegeman2011-107,haegeman2016-94,fishman2022-4} with SPAM errors applied.
The measured order deviates slightly from the numerical results, as the latter do not include decoherence or control errors during the evolution.
The two distinct quench behaviors are also found in the nearest-neighbor Ising chain~\cite{calabrese2011-106,heyl2013-110}.

\section{Discussion}

We have presented a detour protocol that prepares ordered states without crossing the critical line.
Along the detour the excitations stay local, so two coupled spins describe the whole array and optimal control becomes feasible at a cost independent of system size.
On rings of up to $64$ atoms, the prepared N\'eel state cannot be distinguished from the ideal one within the SPAM errors, and a further ramp inside the ordered phase yields order across the whole ring, which a sweep through the transition does not reach.
In simulations, the optimized pulse is robust against control errors and tolerates them better than a resonant $\pi$ pulse (see End Matter).
The protocol also applies in two dimensions, as we show for square lattices (see End Matter).
Because it selects one of the two N\'eel patterns deterministically and uses only a fraction of the coherence time, it gives direct access to the dynamics of prepared domains and interfaces, such as false-vacuum decay~\cite{Lagnese2021-104,darbha2024-110,vodeb2025-21,chao2026-136,pavesic2026_7} and interface dynamics~\cite{balducci2022-129,Balducci2023-107,pavesic2025-111,krinitsin2025-134,diMarcantonio2026-9}.

\begin{acknowledgments}
We thank Arinjoy De and Kenneth R. Brown for fruitful discussions. 
We acknowledge the use of QuEra Computing services, and thank the entire QuEra team for their contributions toward the successful operation of the Aquila simulator.
This research used resources of the National Energy Research Scientific Computing Center (NERSC), which is supported by the Office of Science of the U.S. Department of Energy under Contract No. DE-AC02-05CH11231 using NERSC award DDR-ERCAP0034148.
\end{acknowledgments}

\textit{Competing interests}---No competing interests to declare.

\bibliography{ref}

\begin{thebibliography}{52}%
\makeatletter
\providecommand \@ifxundefined [1]{%
 \@ifx{#1\undefined}
}%
\providecommand \@ifnum [1]{%
 \ifnum #1\expandafter \@firstoftwo
 \else \expandafter \@secondoftwo
 \fi
}%
\providecommand \@ifx [1]{%
 \ifx #1\expandafter \@firstoftwo
 \else \expandafter \@secondoftwo
 \fi
}%
\providecommand \natexlab [1]{#1}%
\providecommand \enquote  [1]{``#1''}%
\providecommand \bibnamefont  [1]{#1}%
\providecommand \bibfnamefont [1]{#1}%
\providecommand \citenamefont [1]{#1}%
\providecommand \href@noop [0]{\@secondoftwo}%
\providecommand \href [0]{\begingroup \@sanitize@url \@href}%
\providecommand \@href[1]{\@@startlink{#1}\@@href}%
\providecommand \@@href[1]{\endgroup#1\@@endlink}%
\providecommand \@sanitize@url [0]{\catcode `\\12\catcode `\$12\catcode
  `\&12\catcode `\#12\catcode `\^12\catcode `\_12\catcode `\%12\relax}%
\providecommand \@@startlink[1]{}%
\providecommand \@@endlink[0]{}%
\providecommand \url  [0]{\begingroup\@sanitize@url \@url }%
\providecommand \@url [1]{\endgroup\@href {#1}{\urlprefix }}%
\providecommand \urlprefix  [0]{URL }%
\providecommand \Eprint [0]{\href }%
\providecommand \doibase [0]{https://doi.org/}%
\providecommand \selectlanguage [0]{\@gobble}%
\providecommand \bibinfo  [0]{\@secondoftwo}%
\providecommand \bibfield  [0]{\@secondoftwo}%
\providecommand \translation [1]{[#1]}%
\providecommand \BibitemOpen [0]{}%
\providecommand \bibitemStop [0]{}%
\providecommand \bibitemNoStop [0]{.\EOS\space}%
\providecommand \EOS [0]{\spacefactor3000\relax}%
\providecommand \BibitemShut  [1]{\csname bibitem#1\endcsname}%
\let\auto@bib@innerbib\@empty
\bibitem [{\citenamefont {Bernien}\ \emph {et~al.}(2017)\citenamefont
  {Bernien}, \citenamefont {Schwartz}, \citenamefont {Keesling}, \citenamefont
  {Levine}, \citenamefont {Omran}, \citenamefont {Pichler}, \citenamefont
  {Choi}, \citenamefont {Zibrov}, \citenamefont {Endres}, \citenamefont
  {Greiner} \emph {et~al.}}]{bernien2017probing}%
  \BibitemOpen
  \bibfield  {author} {\bibinfo {author} {\bibfnamefont {H.}~\bibnamefont
  {Bernien}}, \bibinfo {author} {\bibfnamefont {S.}~\bibnamefont {Schwartz}},
  \bibinfo {author} {\bibfnamefont {A.}~\bibnamefont {Keesling}}, \bibinfo
  {author} {\bibfnamefont {H.}~\bibnamefont {Levine}}, \bibinfo {author}
  {\bibfnamefont {A.}~\bibnamefont {Omran}}, \bibinfo {author} {\bibfnamefont
  {H.}~\bibnamefont {Pichler}}, \bibinfo {author} {\bibfnamefont
  {S.}~\bibnamefont {Choi}}, \bibinfo {author} {\bibfnamefont {A.~S.}\
  \bibnamefont {Zibrov}}, \bibinfo {author} {\bibfnamefont {M.}~\bibnamefont
  {Endres}}, \bibinfo {author} {\bibfnamefont {M.}~\bibnamefont {Greiner}},
  \emph {et~al.},\ }\bibfield  {title} {\bibinfo {title} {Probing many-body
  dynamics on a 51-atom quantum simulator},\ }\href
  {https://doi.org/10.1038/nature24622} {\bibfield  {journal} {\bibinfo
  {journal} {Nature}\ }\textbf {\bibinfo {volume} {551}},\ \bibinfo {pages}
  {579} (\bibinfo {year} {2017})}\BibitemShut {NoStop}%
\bibitem [{\citenamefont {Zhang}\ \emph {et~al.}(2017)\citenamefont {Zhang},
  \citenamefont {Pagano}, \citenamefont {Hess}, \citenamefont {Kyprianidis},
  \citenamefont {Becker}, \citenamefont {Kaplan}, \citenamefont {Gorshkov},
  \citenamefont {Gong},\ and\ \citenamefont {Monroe}}]{zhang2017observation}%
  \BibitemOpen
  \bibfield  {author} {\bibinfo {author} {\bibfnamefont {J.}~\bibnamefont
  {Zhang}}, \bibinfo {author} {\bibfnamefont {G.}~\bibnamefont {Pagano}},
  \bibinfo {author} {\bibfnamefont {P.~W.}\ \bibnamefont {Hess}}, \bibinfo
  {author} {\bibfnamefont {A.}~\bibnamefont {Kyprianidis}}, \bibinfo {author}
  {\bibfnamefont {P.}~\bibnamefont {Becker}}, \bibinfo {author} {\bibfnamefont
  {H.}~\bibnamefont {Kaplan}}, \bibinfo {author} {\bibfnamefont {A.~V.}\
  \bibnamefont {Gorshkov}}, \bibinfo {author} {\bibfnamefont {Z.-X.}\
  \bibnamefont {Gong}},\ and\ \bibinfo {author} {\bibfnamefont
  {C.}~\bibnamefont {Monroe}},\ }\bibfield  {title} {\bibinfo {title}
  {Observation of a many-body dynamical phase transition with a 53-qubit
  quantum simulator},\ }\href {https://doi.org/10.1038/nature24654} {\bibfield
  {journal} {\bibinfo  {journal} {Nature}\ }\textbf {\bibinfo {volume} {551}},\
  \bibinfo {pages} {601} (\bibinfo {year} {2017})}\BibitemShut {NoStop}%
\bibitem [{\citenamefont {Ebadi}\ \emph {et~al.}(2021)\citenamefont {Ebadi},
  \citenamefont {Wang}, \citenamefont {Levine}, \citenamefont {Keesling},
  \citenamefont {Semeghini}, \citenamefont {Omran}, \citenamefont {Bluvstein},
  \citenamefont {Samajdar}, \citenamefont {Pichler}, \citenamefont {Ho},
  \citenamefont {Choi}, \citenamefont {Sachdev}, \citenamefont {Greiner},
  \citenamefont {Vuleti{\'{c}}},\ and\ \citenamefont {Lukin}}]{ebadi2021-595}%
  \BibitemOpen
  \bibfield  {author} {\bibinfo {author} {\bibfnamefont {S.}~\bibnamefont
  {Ebadi}}, \bibinfo {author} {\bibfnamefont {T.~T.}\ \bibnamefont {Wang}},
  \bibinfo {author} {\bibfnamefont {H.}~\bibnamefont {Levine}}, \bibinfo
  {author} {\bibfnamefont {A.}~\bibnamefont {Keesling}}, \bibinfo {author}
  {\bibfnamefont {G.}~\bibnamefont {Semeghini}}, \bibinfo {author}
  {\bibfnamefont {A.}~\bibnamefont {Omran}}, \bibinfo {author} {\bibfnamefont
  {D.}~\bibnamefont {Bluvstein}}, \bibinfo {author} {\bibfnamefont
  {R.}~\bibnamefont {Samajdar}}, \bibinfo {author} {\bibfnamefont
  {H.}~\bibnamefont {Pichler}}, \bibinfo {author} {\bibfnamefont {W.~W.}\
  \bibnamefont {Ho}}, \bibinfo {author} {\bibfnamefont {S.}~\bibnamefont
  {Choi}}, \bibinfo {author} {\bibfnamefont {S.}~\bibnamefont {Sachdev}},
  \bibinfo {author} {\bibfnamefont {M.}~\bibnamefont {Greiner}}, \bibinfo
  {author} {\bibfnamefont {V.}~\bibnamefont {Vuleti{\'{c}}}},\ and\ \bibinfo
  {author} {\bibfnamefont {M.~D.}\ \bibnamefont {Lukin}},\ }\bibfield  {title}
  {\bibinfo {title} {Quantum phases of matter on a 256-atom programmable
  quantum simulator},\ }\href {https://doi.org/10.1038/s41586-021-03582-4}
  {\bibfield  {journal} {\bibinfo  {journal} {Nature}\ }\textbf {\bibinfo
  {volume} {595}},\ \bibinfo {pages} {227} (\bibinfo {year}
  {2021})}\BibitemShut {NoStop}%
\bibitem [{\citenamefont {Scholl}\ \emph {et~al.}(2021)\citenamefont {Scholl},
  \citenamefont {Schuler}, \citenamefont {Williams}, \citenamefont
  {Eberharter}, \citenamefont {Barredo}, \citenamefont {Schymik}, \citenamefont
  {Lienhard}, \citenamefont {Henry}, \citenamefont {Lang}, \citenamefont
  {Lahaye}, \citenamefont {L{\"a}uchli},\ and\ \citenamefont
  {Browaeys}}]{scholl2021-595}%
  \BibitemOpen
  \bibfield  {author} {\bibinfo {author} {\bibfnamefont {P.}~\bibnamefont
  {Scholl}}, \bibinfo {author} {\bibfnamefont {M.}~\bibnamefont {Schuler}},
  \bibinfo {author} {\bibfnamefont {H.~J.}\ \bibnamefont {Williams}}, \bibinfo
  {author} {\bibfnamefont {A.~A.}\ \bibnamefont {Eberharter}}, \bibinfo
  {author} {\bibfnamefont {D.}~\bibnamefont {Barredo}}, \bibinfo {author}
  {\bibfnamefont {K.-N.}\ \bibnamefont {Schymik}}, \bibinfo {author}
  {\bibfnamefont {V.}~\bibnamefont {Lienhard}}, \bibinfo {author}
  {\bibfnamefont {L.-P.}\ \bibnamefont {Henry}}, \bibinfo {author}
  {\bibfnamefont {T.~C.}\ \bibnamefont {Lang}}, \bibinfo {author}
  {\bibfnamefont {T.}~\bibnamefont {Lahaye}}, \bibinfo {author} {\bibfnamefont
  {A.~M.}\ \bibnamefont {L{\"a}uchli}},\ and\ \bibinfo {author} {\bibfnamefont
  {A.}~\bibnamefont {Browaeys}},\ }\bibfield  {title} {\bibinfo {title}
  {Quantum simulation of 2d antiferromagnets with hundreds of rydberg atoms},\
  }\href {https://doi.org/10.1038/s41586-021-03585-1} {\bibfield  {journal}
  {\bibinfo  {journal} {Nature}\ }\textbf {\bibinfo {volume} {595}},\ \bibinfo
  {pages} {233} (\bibinfo {year} {2021})}\BibitemShut {NoStop}%
\bibitem [{\citenamefont {Guo}\ \emph {et~al.}(2024)\citenamefont {Guo},
  \citenamefont {Wu}, \citenamefont {Ye}, \citenamefont {Zhang}, \citenamefont
  {Lian}, \citenamefont {Yao}, \citenamefont {Wang}, \citenamefont {Yan},
  \citenamefont {Yi}, \citenamefont {Xu}, \citenamefont {Li}, \citenamefont
  {Hou}, \citenamefont {Xu}, \citenamefont {Guo}, \citenamefont {Zhang},
  \citenamefont {Qi}, \citenamefont {Zhou}, \citenamefont {He},\ and\
  \citenamefont {Duan}}]{guo2024-630}%
  \BibitemOpen
  \bibfield  {author} {\bibinfo {author} {\bibfnamefont {S.-A.}\ \bibnamefont
  {Guo}}, \bibinfo {author} {\bibfnamefont {Y.-K.}\ \bibnamefont {Wu}},
  \bibinfo {author} {\bibfnamefont {J.}~\bibnamefont {Ye}}, \bibinfo {author}
  {\bibfnamefont {L.}~\bibnamefont {Zhang}}, \bibinfo {author} {\bibfnamefont
  {W.-Q.}\ \bibnamefont {Lian}}, \bibinfo {author} {\bibfnamefont
  {R.}~\bibnamefont {Yao}}, \bibinfo {author} {\bibfnamefont {Y.}~\bibnamefont
  {Wang}}, \bibinfo {author} {\bibfnamefont {R.-Y.}\ \bibnamefont {Yan}},
  \bibinfo {author} {\bibfnamefont {Y.-J.}\ \bibnamefont {Yi}}, \bibinfo
  {author} {\bibfnamefont {Y.-L.}\ \bibnamefont {Xu}}, \bibinfo {author}
  {\bibfnamefont {B.-W.}\ \bibnamefont {Li}}, \bibinfo {author} {\bibfnamefont
  {Y.-H.}\ \bibnamefont {Hou}}, \bibinfo {author} {\bibfnamefont {Y.-Z.}\
  \bibnamefont {Xu}}, \bibinfo {author} {\bibfnamefont {W.-X.}\ \bibnamefont
  {Guo}}, \bibinfo {author} {\bibfnamefont {C.}~\bibnamefont {Zhang}}, \bibinfo
  {author} {\bibfnamefont {B.-X.}\ \bibnamefont {Qi}}, \bibinfo {author}
  {\bibfnamefont {Z.-C.}\ \bibnamefont {Zhou}}, \bibinfo {author}
  {\bibfnamefont {L.}~\bibnamefont {He}},\ and\ \bibinfo {author}
  {\bibfnamefont {L.-M.}\ \bibnamefont {Duan}},\ }\bibfield  {title} {\bibinfo
  {title} {A site-resolved two-dimensional quantum simulator with hundreds of
  trapped ions},\ }\href {https://doi.org/10.1038/s41586-024-07459-0}
  {\bibfield  {journal} {\bibinfo  {journal} {Nature}\ }\textbf {\bibinfo
  {volume} {630}},\ \bibinfo {pages} {613} (\bibinfo {year}
  {2024})}\BibitemShut {NoStop}%
\bibitem [{\citenamefont {Manovitz}\ \emph {et~al.}(2025)\citenamefont
  {Manovitz}, \citenamefont {Li}, \citenamefont {Ebadi}, \citenamefont
  {Samajdar}, \citenamefont {Geim}, \citenamefont {Evered}, \citenamefont
  {Bluvstein}, \citenamefont {Zhou}, \citenamefont {Koyluoglu}, \citenamefont
  {Feldmeier}, \citenamefont {Dolgirev}, \citenamefont {Maskara}, \citenamefont
  {Kalinowski}, \citenamefont {Sachdev}, \citenamefont {Huse}, \citenamefont
  {Greiner}, \citenamefont {Vuleti{\'{c}}},\ and\ \citenamefont
  {Lukin}}]{manovitz2025-638}%
  \BibitemOpen
  \bibfield  {author} {\bibinfo {author} {\bibfnamefont {T.}~\bibnamefont
  {Manovitz}}, \bibinfo {author} {\bibfnamefont {S.~H.}\ \bibnamefont {Li}},
  \bibinfo {author} {\bibfnamefont {S.}~\bibnamefont {Ebadi}}, \bibinfo
  {author} {\bibfnamefont {R.}~\bibnamefont {Samajdar}}, \bibinfo {author}
  {\bibfnamefont {A.~A.}\ \bibnamefont {Geim}}, \bibinfo {author}
  {\bibfnamefont {S.~J.}\ \bibnamefont {Evered}}, \bibinfo {author}
  {\bibfnamefont {D.}~\bibnamefont {Bluvstein}}, \bibinfo {author}
  {\bibfnamefont {H.}~\bibnamefont {Zhou}}, \bibinfo {author} {\bibfnamefont
  {N.~U.}\ \bibnamefont {Koyluoglu}}, \bibinfo {author} {\bibfnamefont
  {J.}~\bibnamefont {Feldmeier}}, \bibinfo {author} {\bibfnamefont {P.~E.}\
  \bibnamefont {Dolgirev}}, \bibinfo {author} {\bibfnamefont {N.}~\bibnamefont
  {Maskara}}, \bibinfo {author} {\bibfnamefont {M.}~\bibnamefont {Kalinowski}},
  \bibinfo {author} {\bibfnamefont {S.}~\bibnamefont {Sachdev}}, \bibinfo
  {author} {\bibfnamefont {D.~A.}\ \bibnamefont {Huse}}, \bibinfo {author}
  {\bibfnamefont {M.}~\bibnamefont {Greiner}}, \bibinfo {author} {\bibfnamefont
  {V.}~\bibnamefont {Vuleti{\'{c}}}},\ and\ \bibinfo {author} {\bibfnamefont
  {M.~D.}\ \bibnamefont {Lukin}},\ }\bibfield  {title} {\bibinfo {title}
  {Quantum coarsening and collective dynamics on a programmable simulator},\
  }\href {https://doi.org/10.1038/s41586-024-08353-5} {\bibfield  {journal}
  {\bibinfo  {journal} {Nature}\ }\textbf {\bibinfo {volume} {638}},\ \bibinfo
  {pages} {86} (\bibinfo {year} {2025})}\BibitemShut {NoStop}%
\bibitem [{\citenamefont {Gonz{\'a}lez-Cuadra}\ \emph
  {et~al.}(2025)\citenamefont {Gonz{\'a}lez-Cuadra}, \citenamefont {Hamdan},
  \citenamefont {Zache}, \citenamefont {Braverman}, \citenamefont
  {Kornja{\v{c}}a}, \citenamefont {Lukin}, \citenamefont {Cant{\'u}},
  \citenamefont {Liu}, \citenamefont {Wang}, \citenamefont {Keesling},
  \citenamefont {Lukin}, \citenamefont {Zoller},\ and\ \citenamefont
  {Bylinskii}}]{gonzalez-cuadra2025-642}%
  \BibitemOpen
  \bibfield  {author} {\bibinfo {author} {\bibfnamefont {D.}~\bibnamefont
  {Gonz{\'a}lez-Cuadra}}, \bibinfo {author} {\bibfnamefont {M.}~\bibnamefont
  {Hamdan}}, \bibinfo {author} {\bibfnamefont {T.~V.}\ \bibnamefont {Zache}},
  \bibinfo {author} {\bibfnamefont {B.}~\bibnamefont {Braverman}}, \bibinfo
  {author} {\bibfnamefont {M.}~\bibnamefont {Kornja{\v{c}}a}}, \bibinfo
  {author} {\bibfnamefont {A.}~\bibnamefont {Lukin}}, \bibinfo {author}
  {\bibfnamefont {S.~H.}\ \bibnamefont {Cant{\'u}}}, \bibinfo {author}
  {\bibfnamefont {F.}~\bibnamefont {Liu}}, \bibinfo {author} {\bibfnamefont
  {S.-T.}\ \bibnamefont {Wang}}, \bibinfo {author} {\bibfnamefont
  {A.}~\bibnamefont {Keesling}}, \bibinfo {author} {\bibfnamefont {M.~D.}\
  \bibnamefont {Lukin}}, \bibinfo {author} {\bibfnamefont {P.}~\bibnamefont
  {Zoller}},\ and\ \bibinfo {author} {\bibfnamefont {A.}~\bibnamefont
  {Bylinskii}},\ }\bibfield  {title} {\bibinfo {title} {Observation of string
  breaking on a (2 + 1)d rydberg quantum simulator},\ }\href
  {https://doi.org/10.1038/s41586-025-09051-6} {\bibfield  {journal} {\bibinfo
  {journal} {Nature}\ }\textbf {\bibinfo {volume} {642}},\ \bibinfo {pages}
  {321} (\bibinfo {year} {2025})}\BibitemShut {NoStop}%
\bibitem [{\citenamefont {Kibble}(1976)}]{Kibble1976-9}%
  \BibitemOpen
  \bibfield  {author} {\bibinfo {author} {\bibfnamefont {T.~W.~B.}\
  \bibnamefont {Kibble}},\ }\bibfield  {title} {\bibinfo {title} {Topology of
  cosmic domains and strings},\ }\href
  {https://doi.org/10.1088/0305-4470/9/8/029} {\bibfield  {journal} {\bibinfo
  {journal} {Journal of Physics A: Mathematical and General}\ }\textbf
  {\bibinfo {volume} {9}},\ \bibinfo {pages} {1387} (\bibinfo {year}
  {1976})}\BibitemShut {NoStop}%
\bibitem [{\citenamefont {Zurek}(1985)}]{zurek1985-317}%
  \BibitemOpen
  \bibfield  {author} {\bibinfo {author} {\bibfnamefont {W.~H.}\ \bibnamefont
  {Zurek}},\ }\bibfield  {title} {\bibinfo {title} {Cosmological experiments in
  superfluid helium?},\ }\href {https://doi.org/10.1038/317505a0} {\bibfield
  {journal} {\bibinfo  {journal} {Nature}\ }\textbf {\bibinfo {volume} {317}},\
  \bibinfo {pages} {505} (\bibinfo {year} {1985})}\BibitemShut {NoStop}%
\bibitem [{\citenamefont {Zurek}\ \emph {et~al.}(2005)\citenamefont {Zurek},
  \citenamefont {Dorner},\ and\ \citenamefont {Zoller}}]{Zurek2005-95}%
  \BibitemOpen
  \bibfield  {author} {\bibinfo {author} {\bibfnamefont {W.~H.}\ \bibnamefont
  {Zurek}}, \bibinfo {author} {\bibfnamefont {U.}~\bibnamefont {Dorner}},\ and\
  \bibinfo {author} {\bibfnamefont {P.}~\bibnamefont {Zoller}},\ }\bibfield
  {title} {\bibinfo {title} {Dynamics of a quantum phase transition},\ }\href
  {https://doi.org/10.1103/PhysRevLett.95.105701} {\bibfield  {journal}
  {\bibinfo  {journal} {Phys. Rev. Lett.}\ }\textbf {\bibinfo {volume} {95}},\
  \bibinfo {pages} {105701} (\bibinfo {year} {2005})}\BibitemShut {NoStop}%
\bibitem [{\citenamefont {Dziarmaga}(2005)}]{Dziarmaga2005-95}%
  \BibitemOpen
  \bibfield  {author} {\bibinfo {author} {\bibfnamefont {J.}~\bibnamefont
  {Dziarmaga}},\ }\bibfield  {title} {\bibinfo {title} {Dynamics of a quantum
  phase transition: Exact solution of the quantum ising model},\ }\href
  {https://doi.org/10.1103/PhysRevLett.95.245701} {\bibfield  {journal}
  {\bibinfo  {journal} {Phys. Rev. Lett.}\ }\textbf {\bibinfo {volume} {95}},\
  \bibinfo {pages} {245701} (\bibinfo {year} {2005})}\BibitemShut {NoStop}%
\bibitem [{\citenamefont {Polkovnikov}(2005)}]{polkovnikov2005-72}%
  \BibitemOpen
  \bibfield  {author} {\bibinfo {author} {\bibfnamefont {A.}~\bibnamefont
  {Polkovnikov}},\ }\bibfield  {title} {\bibinfo {title} {Universal adiabatic
  dynamics in the vicinity of a quantum critical point},\ }\href
  {https://doi.org/10.1103/PhysRevB.72.161201} {\bibfield  {journal} {\bibinfo
  {journal} {Phys. Rev. B}\ }\textbf {\bibinfo {volume} {72}},\ \bibinfo
  {pages} {161201(R)} (\bibinfo {year} {2005})}\BibitemShut {NoStop}%
\bibitem [{\citenamefont {del Campo}\ and\ \citenamefont
  {Zurek}(2014)}]{delCampo2014-29}%
  \BibitemOpen
  \bibfield  {author} {\bibinfo {author} {\bibfnamefont {A.}~\bibnamefont {del
  Campo}}\ and\ \bibinfo {author} {\bibfnamefont {W.~H.}\ \bibnamefont
  {Zurek}},\ }\bibfield  {title} {\bibinfo {title} {Universality of phase
  transition dynamics: Topological defects from symmetry breaking},\ }\href
  {https://doi.org/10.1142/S0217751X1430018X} {\bibfield  {journal} {\bibinfo
  {journal} {International Journal of Modern Physics A}\ }\textbf {\bibinfo
  {volume} {29}},\ \bibinfo {pages} {1430018} (\bibinfo {year}
  {2014})}\BibitemShut {NoStop}%
\bibitem [{\citenamefont {Keesling}\ \emph {et~al.}(2019)\citenamefont
  {Keesling}, \citenamefont {Omran}, \citenamefont {Levine}, \citenamefont
  {Bernien}, \citenamefont {Pichler}, \citenamefont {Choi}, \citenamefont
  {Samajdar}, \citenamefont {Schwartz}, \citenamefont {Silvi}, \citenamefont
  {Sachdev}, \citenamefont {Zoller}, \citenamefont {Endres}, \citenamefont
  {Greiner}, \citenamefont {Vuleti{\'{c}}},\ and\ \citenamefont
  {Lukin}}]{keesling2019-568}%
  \BibitemOpen
  \bibfield  {author} {\bibinfo {author} {\bibfnamefont {A.}~\bibnamefont
  {Keesling}}, \bibinfo {author} {\bibfnamefont {A.}~\bibnamefont {Omran}},
  \bibinfo {author} {\bibfnamefont {H.}~\bibnamefont {Levine}}, \bibinfo
  {author} {\bibfnamefont {H.}~\bibnamefont {Bernien}}, \bibinfo {author}
  {\bibfnamefont {H.}~\bibnamefont {Pichler}}, \bibinfo {author} {\bibfnamefont
  {S.}~\bibnamefont {Choi}}, \bibinfo {author} {\bibfnamefont {R.}~\bibnamefont
  {Samajdar}}, \bibinfo {author} {\bibfnamefont {S.}~\bibnamefont {Schwartz}},
  \bibinfo {author} {\bibfnamefont {P.}~\bibnamefont {Silvi}}, \bibinfo
  {author} {\bibfnamefont {S.}~\bibnamefont {Sachdev}}, \bibinfo {author}
  {\bibfnamefont {P.}~\bibnamefont {Zoller}}, \bibinfo {author} {\bibfnamefont
  {M.}~\bibnamefont {Endres}}, \bibinfo {author} {\bibfnamefont
  {M.}~\bibnamefont {Greiner}}, \bibinfo {author} {\bibfnamefont
  {V.}~\bibnamefont {Vuleti{\'{c}}}},\ and\ \bibinfo {author} {\bibfnamefont
  {M.~D.}\ \bibnamefont {Lukin}},\ }\bibfield  {title} {\bibinfo {title}
  {Quantum kibble--zurek mechanism and critical dynamics on a programmable
  rydberg simulator},\ }\href {https://doi.org/10.1038/s41586-019-1070-1}
  {\bibfield  {journal} {\bibinfo  {journal} {Nature}\ }\textbf {\bibinfo
  {volume} {568}},\ \bibinfo {pages} {207} (\bibinfo {year}
  {2019})}\BibitemShut {NoStop}%
\bibitem [{\citenamefont {King}\ \emph {et~al.}(2022)\citenamefont {King},
  \citenamefont {Suzuki}, \citenamefont {Raymond}, \citenamefont {Zucca},
  \citenamefont {Lanting}, \citenamefont {Altomare}, \citenamefont {Berkley},
  \citenamefont {Ejtemaee}, \citenamefont {Hoskinson}, \citenamefont {Huang},
  \citenamefont {Ladizinsky}, \citenamefont {MacDonald}, \citenamefont
  {Marsden}, \citenamefont {Oh}, \citenamefont {Poulin-Lamarre}, \citenamefont
  {Reis}, \citenamefont {Rich}, \citenamefont {Sato}, \citenamefont
  {Whittaker}, \citenamefont {Yao}, \citenamefont {Harris}, \citenamefont
  {Lidar}, \citenamefont {Nishimori},\ and\ \citenamefont
  {Amin}}]{king2022-18}%
  \BibitemOpen
  \bibfield  {author} {\bibinfo {author} {\bibfnamefont {A.~D.}\ \bibnamefont
  {King}}, \bibinfo {author} {\bibfnamefont {S.}~\bibnamefont {Suzuki}},
  \bibinfo {author} {\bibfnamefont {J.}~\bibnamefont {Raymond}}, \bibinfo
  {author} {\bibfnamefont {A.}~\bibnamefont {Zucca}}, \bibinfo {author}
  {\bibfnamefont {T.}~\bibnamefont {Lanting}}, \bibinfo {author} {\bibfnamefont
  {F.}~\bibnamefont {Altomare}}, \bibinfo {author} {\bibfnamefont {A.~J.}\
  \bibnamefont {Berkley}}, \bibinfo {author} {\bibfnamefont {S.}~\bibnamefont
  {Ejtemaee}}, \bibinfo {author} {\bibfnamefont {E.}~\bibnamefont {Hoskinson}},
  \bibinfo {author} {\bibfnamefont {S.}~\bibnamefont {Huang}}, \bibinfo
  {author} {\bibfnamefont {E.}~\bibnamefont {Ladizinsky}}, \bibinfo {author}
  {\bibfnamefont {A.~J.~R.}\ \bibnamefont {MacDonald}}, \bibinfo {author}
  {\bibfnamefont {G.}~\bibnamefont {Marsden}}, \bibinfo {author} {\bibfnamefont
  {T.}~\bibnamefont {Oh}}, \bibinfo {author} {\bibfnamefont {G.}~\bibnamefont
  {Poulin-Lamarre}}, \bibinfo {author} {\bibfnamefont {M.}~\bibnamefont
  {Reis}}, \bibinfo {author} {\bibfnamefont {C.}~\bibnamefont {Rich}}, \bibinfo
  {author} {\bibfnamefont {Y.}~\bibnamefont {Sato}}, \bibinfo {author}
  {\bibfnamefont {J.~D.}\ \bibnamefont {Whittaker}}, \bibinfo {author}
  {\bibfnamefont {J.}~\bibnamefont {Yao}}, \bibinfo {author} {\bibfnamefont
  {R.}~\bibnamefont {Harris}}, \bibinfo {author} {\bibfnamefont {D.~A.}\
  \bibnamefont {Lidar}}, \bibinfo {author} {\bibfnamefont {H.}~\bibnamefont
  {Nishimori}},\ and\ \bibinfo {author} {\bibfnamefont {M.~H.}\ \bibnamefont
  {Amin}},\ }\bibfield  {title} {\bibinfo {title} {Coherent quantum annealing
  in a programmable 2,000{\thinspace}qubit ising chain},\ }\href
  {https://doi.org/10.1038/s41567-022-01741-6} {\bibfield  {journal} {\bibinfo
  {journal} {Nature Physics}\ }\textbf {\bibinfo {volume} {18}},\ \bibinfo
  {pages} {1324} (\bibinfo {year} {2022})}\BibitemShut {NoStop}%
\bibitem [{\citenamefont {King}\ \emph {et~al.}(2023)\citenamefont {King},
  \citenamefont {Raymond}, \citenamefont {Lanting}, \citenamefont {Harris},
  \citenamefont {Zucca}, \citenamefont {Altomare}, \citenamefont {Berkley},
  \citenamefont {Boothby}, \citenamefont {Ejtemaee}, \citenamefont {Enderud},
  \citenamefont {Hoskinson}, \citenamefont {Huang}, \citenamefont {Ladizinsky},
  \citenamefont {MacDonald}, \citenamefont {Marsden}, \citenamefont {Molavi},
  \citenamefont {Oh}, \citenamefont {Poulin-Lamarre}, \citenamefont {Reis},
  \citenamefont {Rich}, \citenamefont {Sato}, \citenamefont {Tsai},
  \citenamefont {Volkmann}, \citenamefont {Whittaker}, \citenamefont {Yao},
  \citenamefont {Sandvik},\ and\ \citenamefont {Amin}}]{king2023-617}%
  \BibitemOpen
  \bibfield  {author} {\bibinfo {author} {\bibfnamefont {A.~D.}\ \bibnamefont
  {King}}, \bibinfo {author} {\bibfnamefont {J.}~\bibnamefont {Raymond}},
  \bibinfo {author} {\bibfnamefont {T.}~\bibnamefont {Lanting}}, \bibinfo
  {author} {\bibfnamefont {R.}~\bibnamefont {Harris}}, \bibinfo {author}
  {\bibfnamefont {A.}~\bibnamefont {Zucca}}, \bibinfo {author} {\bibfnamefont
  {F.}~\bibnamefont {Altomare}}, \bibinfo {author} {\bibfnamefont {A.~J.}\
  \bibnamefont {Berkley}}, \bibinfo {author} {\bibfnamefont {K.}~\bibnamefont
  {Boothby}}, \bibinfo {author} {\bibfnamefont {S.}~\bibnamefont {Ejtemaee}},
  \bibinfo {author} {\bibfnamefont {C.}~\bibnamefont {Enderud}}, \bibinfo
  {author} {\bibfnamefont {E.}~\bibnamefont {Hoskinson}}, \bibinfo {author}
  {\bibfnamefont {S.}~\bibnamefont {Huang}}, \bibinfo {author} {\bibfnamefont
  {E.}~\bibnamefont {Ladizinsky}}, \bibinfo {author} {\bibfnamefont {A.~J.~R.}\
  \bibnamefont {MacDonald}}, \bibinfo {author} {\bibfnamefont {G.}~\bibnamefont
  {Marsden}}, \bibinfo {author} {\bibfnamefont {R.}~\bibnamefont {Molavi}},
  \bibinfo {author} {\bibfnamefont {T.}~\bibnamefont {Oh}}, \bibinfo {author}
  {\bibfnamefont {G.}~\bibnamefont {Poulin-Lamarre}}, \bibinfo {author}
  {\bibfnamefont {M.}~\bibnamefont {Reis}}, \bibinfo {author} {\bibfnamefont
  {C.}~\bibnamefont {Rich}}, \bibinfo {author} {\bibfnamefont {Y.}~\bibnamefont
  {Sato}}, \bibinfo {author} {\bibfnamefont {N.}~\bibnamefont {Tsai}}, \bibinfo
  {author} {\bibfnamefont {M.}~\bibnamefont {Volkmann}}, \bibinfo {author}
  {\bibfnamefont {J.~D.}\ \bibnamefont {Whittaker}}, \bibinfo {author}
  {\bibfnamefont {J.}~\bibnamefont {Yao}}, \bibinfo {author} {\bibfnamefont
  {A.~W.}\ \bibnamefont {Sandvik}},\ and\ \bibinfo {author} {\bibfnamefont
  {M.~H.}\ \bibnamefont {Amin}},\ }\bibfield  {title} {\bibinfo {title}
  {Quantum critical dynamics in a 5,000-qubit programmable spin glass},\ }\href
  {https://doi.org/10.1038/s41586-023-05867-2} {\bibfield  {journal} {\bibinfo
  {journal} {Nature}\ }\textbf {\bibinfo {volume} {617}},\ \bibinfo {pages}
  {61} (\bibinfo {year} {2023})}\BibitemShut {NoStop}%
\bibitem [{\citenamefont {Zhang}\ \emph {et~al.}(2025)\citenamefont {Zhang},
  \citenamefont {Wang}, \citenamefont {Zhang}, \citenamefont {Wang},
  \citenamefont {Du}, \citenamefont {Li}, \citenamefont {Wu}, \citenamefont
  {Li}, \citenamefont {Hu}, \citenamefont {Zhai},\ and\ \citenamefont
  {Chen}}]{zhang2025-135}%
  \BibitemOpen
  \bibfield  {author} {\bibinfo {author} {\bibfnamefont {T.}~\bibnamefont
  {Zhang}}, \bibinfo {author} {\bibfnamefont {H.}~\bibnamefont {Wang}},
  \bibinfo {author} {\bibfnamefont {W.}~\bibnamefont {Zhang}}, \bibinfo
  {author} {\bibfnamefont {Y.}~\bibnamefont {Wang}}, \bibinfo {author}
  {\bibfnamefont {A.}~\bibnamefont {Du}}, \bibinfo {author} {\bibfnamefont
  {Z.}~\bibnamefont {Li}}, \bibinfo {author} {\bibfnamefont {Y.}~\bibnamefont
  {Wu}}, \bibinfo {author} {\bibfnamefont {C.}~\bibnamefont {Li}}, \bibinfo
  {author} {\bibfnamefont {J.}~\bibnamefont {Hu}}, \bibinfo {author}
  {\bibfnamefont {H.}~\bibnamefont {Zhai}},\ and\ \bibinfo {author}
  {\bibfnamefont {W.}~\bibnamefont {Chen}},\ }\bibfield  {title} {\bibinfo
  {title} {Observation of near-critical kibble-zurek scaling in rydberg atom
  arrays},\ }\href {https://doi.org/10.1103/2gwz-65w1} {\bibfield  {journal}
  {\bibinfo  {journal} {Phys. Rev. Lett.}\ }\textbf {\bibinfo {volume} {135}},\
  \bibinfo {pages} {093403} (\bibinfo {year} {2025})}\BibitemShut {NoStop}%
\bibitem [{\citenamefont {Caneva}\ \emph {et~al.}(2009)\citenamefont {Caneva},
  \citenamefont {Murphy}, \citenamefont {Calarco}, \citenamefont {Fazio},
  \citenamefont {Montangero}, \citenamefont {Giovannetti},\ and\ \citenamefont
  {Santoro}}]{caneva2009-103}%
  \BibitemOpen
  \bibfield  {author} {\bibinfo {author} {\bibfnamefont {T.}~\bibnamefont
  {Caneva}}, \bibinfo {author} {\bibfnamefont {M.}~\bibnamefont {Murphy}},
  \bibinfo {author} {\bibfnamefont {T.}~\bibnamefont {Calarco}}, \bibinfo
  {author} {\bibfnamefont {R.}~\bibnamefont {Fazio}}, \bibinfo {author}
  {\bibfnamefont {S.}~\bibnamefont {Montangero}}, \bibinfo {author}
  {\bibfnamefont {V.}~\bibnamefont {Giovannetti}},\ and\ \bibinfo {author}
  {\bibfnamefont {G.~E.}\ \bibnamefont {Santoro}},\ }\bibfield  {title}
  {\bibinfo {title} {Optimal control at the quantum speed limit},\ }\href
  {https://doi.org/10.1103/PhysRevLett.103.240501} {\bibfield  {journal}
  {\bibinfo  {journal} {Phys. Rev. Lett.}\ }\textbf {\bibinfo {volume} {103}},\
  \bibinfo {pages} {240501} (\bibinfo {year} {2009})}\BibitemShut {NoStop}%
\bibitem [{\citenamefont {Omran}\ \emph {et~al.}(2019)\citenamefont {Omran},
  \citenamefont {Levine}, \citenamefont {Keesling}, \citenamefont {Semeghini},
  \citenamefont {Wang}, \citenamefont {Ebadi}, \citenamefont {Bernien},
  \citenamefont {Zibrov}, \citenamefont {Pichler}, \citenamefont {Choi},
  \citenamefont {Cui}, \citenamefont {Rossignolo}, \citenamefont {Rembold},
  \citenamefont {Montangero}, \citenamefont {Calarco}, \citenamefont {Endres},
  \citenamefont {Greiner}, \citenamefont {Vuletić},\ and\ \citenamefont
  {Lukin}}]{omran2019-365}%
  \BibitemOpen
  \bibfield  {author} {\bibinfo {author} {\bibfnamefont {A.}~\bibnamefont
  {Omran}}, \bibinfo {author} {\bibfnamefont {H.}~\bibnamefont {Levine}},
  \bibinfo {author} {\bibfnamefont {A.}~\bibnamefont {Keesling}}, \bibinfo
  {author} {\bibfnamefont {G.}~\bibnamefont {Semeghini}}, \bibinfo {author}
  {\bibfnamefont {T.~T.}\ \bibnamefont {Wang}}, \bibinfo {author}
  {\bibfnamefont {S.}~\bibnamefont {Ebadi}}, \bibinfo {author} {\bibfnamefont
  {H.}~\bibnamefont {Bernien}}, \bibinfo {author} {\bibfnamefont {A.~S.}\
  \bibnamefont {Zibrov}}, \bibinfo {author} {\bibfnamefont {H.}~\bibnamefont
  {Pichler}}, \bibinfo {author} {\bibfnamefont {S.}~\bibnamefont {Choi}},
  \bibinfo {author} {\bibfnamefont {J.}~\bibnamefont {Cui}}, \bibinfo {author}
  {\bibfnamefont {M.}~\bibnamefont {Rossignolo}}, \bibinfo {author}
  {\bibfnamefont {P.}~\bibnamefont {Rembold}}, \bibinfo {author} {\bibfnamefont
  {S.}~\bibnamefont {Montangero}}, \bibinfo {author} {\bibfnamefont
  {T.}~\bibnamefont {Calarco}}, \bibinfo {author} {\bibfnamefont
  {M.}~\bibnamefont {Endres}}, \bibinfo {author} {\bibfnamefont
  {M.}~\bibnamefont {Greiner}}, \bibinfo {author} {\bibfnamefont
  {V.}~\bibnamefont {Vuletić}},\ and\ \bibinfo {author} {\bibfnamefont
  {M.~D.}\ \bibnamefont {Lukin}},\ }\bibfield  {title} {\bibinfo {title}
  {Generation and manipulation of schrödinger cat states in rydberg atom
  arrays},\ }\href {https://doi.org/10.1126/science.aax9743} {\bibfield
  {journal} {\bibinfo  {journal} {Science}\ }\textbf {\bibinfo {volume}
  {365}},\ \bibinfo {pages} {570} (\bibinfo {year} {2019})}\BibitemShut
  {NoStop}%
\bibitem [{\citenamefont {Rams}\ \emph {et~al.}(2019)\citenamefont {Rams},
  \citenamefont {Dziarmaga},\ and\ \citenamefont {Zurek}}]{rams2019-123}%
  \BibitemOpen
  \bibfield  {author} {\bibinfo {author} {\bibfnamefont {M.~M.}\ \bibnamefont
  {Rams}}, \bibinfo {author} {\bibfnamefont {J.}~\bibnamefont {Dziarmaga}},\
  and\ \bibinfo {author} {\bibfnamefont {W.~H.}\ \bibnamefont {Zurek}},\
  }\bibfield  {title} {\bibinfo {title} {Symmetry breaking bias and the
  dynamics of a quantum phase transition},\ }\href
  {https://doi.org/10.1103/PhysRevLett.123.130603} {\bibfield  {journal}
  {\bibinfo  {journal} {Phys. Rev. Lett.}\ }\textbf {\bibinfo {volume} {123}},\
  \bibinfo {pages} {130603} (\bibinfo {year} {2019})}\BibitemShut {NoStop}%
\bibitem [{\citenamefont {Chen}\ \emph {et~al.}(2023)\citenamefont {Chen},
  \citenamefont {Bornet}, \citenamefont {Bintz}, \citenamefont {Emperauger},
  \citenamefont {Leclerc}, \citenamefont {Liu}, \citenamefont {Scholl},
  \citenamefont {Barredo}, \citenamefont {Hauschild}, \citenamefont
  {Chatterjee}, \citenamefont {Schuler}, \citenamefont {L{\"a}uchli},
  \citenamefont {Zaletel}, \citenamefont {Lahaye}, \citenamefont {Yao},\ and\
  \citenamefont {Browaeys}}]{chen2023-616}%
  \BibitemOpen
  \bibfield  {author} {\bibinfo {author} {\bibfnamefont {C.}~\bibnamefont
  {Chen}}, \bibinfo {author} {\bibfnamefont {G.}~\bibnamefont {Bornet}},
  \bibinfo {author} {\bibfnamefont {M.}~\bibnamefont {Bintz}}, \bibinfo
  {author} {\bibfnamefont {G.}~\bibnamefont {Emperauger}}, \bibinfo {author}
  {\bibfnamefont {L.}~\bibnamefont {Leclerc}}, \bibinfo {author} {\bibfnamefont
  {V.~S.}\ \bibnamefont {Liu}}, \bibinfo {author} {\bibfnamefont
  {P.}~\bibnamefont {Scholl}}, \bibinfo {author} {\bibfnamefont
  {D.}~\bibnamefont {Barredo}}, \bibinfo {author} {\bibfnamefont
  {J.}~\bibnamefont {Hauschild}}, \bibinfo {author} {\bibfnamefont
  {S.}~\bibnamefont {Chatterjee}}, \bibinfo {author} {\bibfnamefont
  {M.}~\bibnamefont {Schuler}}, \bibinfo {author} {\bibfnamefont {A.~M.}\
  \bibnamefont {L{\"a}uchli}}, \bibinfo {author} {\bibfnamefont {M.~P.}\
  \bibnamefont {Zaletel}}, \bibinfo {author} {\bibfnamefont {T.}~\bibnamefont
  {Lahaye}}, \bibinfo {author} {\bibfnamefont {N.~Y.}\ \bibnamefont {Yao}},\
  and\ \bibinfo {author} {\bibfnamefont {A.}~\bibnamefont {Browaeys}},\
  }\bibfield  {title} {\bibinfo {title} {Continuous symmetry breaking in a
  two-dimensional rydberg array},\ }\href
  {https://doi.org/10.1038/s41586-023-05859-2} {\bibfield  {journal} {\bibinfo
  {journal} {Nature}\ }\textbf {\bibinfo {volume} {616}},\ \bibinfo {pages}
  {691} (\bibinfo {year} {2023})}\BibitemShut {NoStop}%
\bibitem [{\citenamefont {Chao}\ \emph {et~al.}(2026)\citenamefont {Chao},
  \citenamefont {Ge}, \citenamefont {Hua}, \citenamefont {Jia}, \citenamefont
  {Wang}, \citenamefont {Liang}, \citenamefont {Yue}, \citenamefont {Lu},
  \citenamefont {Tey}, \citenamefont {Wang},\ and\ \citenamefont
  {You}}]{chao2026-136}%
  \BibitemOpen
  \bibfield  {author} {\bibinfo {author} {\bibfnamefont {Y.-X.}\ \bibnamefont
  {Chao}}, \bibinfo {author} {\bibfnamefont {P.}~\bibnamefont {Ge}}, \bibinfo
  {author} {\bibfnamefont {Z.-X.}\ \bibnamefont {Hua}}, \bibinfo {author}
  {\bibfnamefont {C.}~\bibnamefont {Jia}}, \bibinfo {author} {\bibfnamefont
  {X.}~\bibnamefont {Wang}}, \bibinfo {author} {\bibfnamefont {X.}~\bibnamefont
  {Liang}}, \bibinfo {author} {\bibfnamefont {Z.}~\bibnamefont {Yue}}, \bibinfo
  {author} {\bibfnamefont {R.}~\bibnamefont {Lu}}, \bibinfo {author}
  {\bibfnamefont {M.~K.}\ \bibnamefont {Tey}}, \bibinfo {author} {\bibfnamefont
  {X.}~\bibnamefont {Wang}},\ and\ \bibinfo {author} {\bibfnamefont
  {L.}~\bibnamefont {You}},\ }\bibfield  {title} {\bibinfo {title} {Probing
  false vacuum decay and bubble nucleation in a rydberg atom array},\ }\href
  {https://doi.org/10.1103/kqzq-fnr4} {\bibfield  {journal} {\bibinfo
  {journal} {Phys. Rev. Lett.}\ }\textbf {\bibinfo {volume} {136}},\ \bibinfo
  {pages} {120407} (\bibinfo {year} {2026})}\BibitemShut {NoStop}%
\bibitem [{\citenamefont {Rava}\ \emph {et~al.}(2025)\citenamefont {Rava},
  \citenamefont {Montanez-Barrera}, \citenamefont {Michielsen},\ and\
  \citenamefont {Vodeb}}]{rava2025_12}%
  \BibitemOpen
  \bibfield  {author} {\bibinfo {author} {\bibfnamefont {A.~B.}\ \bibnamefont
  {Rava}}, \bibinfo {author} {\bibfnamefont {J.~A.}\ \bibnamefont
  {Montanez-Barrera}}, \bibinfo {author} {\bibfnamefont {K.}~\bibnamefont
  {Michielsen}},\ and\ \bibinfo {author} {\bibfnamefont {J.}~\bibnamefont
  {Vodeb}},\ }\href {https://arxiv.org/abs/2512.18765} {\bibinfo {title}
  {Interplay of confinement and localization in a programmable rydberg atom
  chain}} (\bibinfo {year} {2025}),\ \Eprint {https://arxiv.org/abs/2512.18765}
  {arXiv:2512.18765 [quant-ph]} \BibitemShut {NoStop}%
\bibitem [{\citenamefont {Wurtz}\ \emph {et~al.}(2023)\citenamefont {Wurtz},
  \citenamefont {Bylinskii}, \citenamefont {Braverman}, \citenamefont
  {Amato-Grill}, \citenamefont {Cantu}, \citenamefont {Huber}, \citenamefont
  {Lukin}, \citenamefont {Liu}, \citenamefont {Weinberg}, \citenamefont {Long},
  \citenamefont {Wang}, \citenamefont {Gemelke},\ and\ \citenamefont
  {Keesling}}]{wurtz2023_06}%
  \BibitemOpen
  \bibfield  {author} {\bibinfo {author} {\bibfnamefont {J.}~\bibnamefont
  {Wurtz}}, \bibinfo {author} {\bibfnamefont {A.}~\bibnamefont {Bylinskii}},
  \bibinfo {author} {\bibfnamefont {B.}~\bibnamefont {Braverman}}, \bibinfo
  {author} {\bibfnamefont {J.}~\bibnamefont {Amato-Grill}}, \bibinfo {author}
  {\bibfnamefont {S.~H.}\ \bibnamefont {Cantu}}, \bibinfo {author}
  {\bibfnamefont {F.}~\bibnamefont {Huber}}, \bibinfo {author} {\bibfnamefont
  {A.}~\bibnamefont {Lukin}}, \bibinfo {author} {\bibfnamefont
  {F.}~\bibnamefont {Liu}}, \bibinfo {author} {\bibfnamefont {P.}~\bibnamefont
  {Weinberg}}, \bibinfo {author} {\bibfnamefont {J.}~\bibnamefont {Long}},
  \bibinfo {author} {\bibfnamefont {S.-T.}\ \bibnamefont {Wang}}, \bibinfo
  {author} {\bibfnamefont {N.}~\bibnamefont {Gemelke}},\ and\ \bibinfo {author}
  {\bibfnamefont {A.}~\bibnamefont {Keesling}},\ }\href
  {https://arxiv.org/abs/2306.11727} {\bibinfo {title} {Aquila: Quera's
  256-qubit neutral-atom quantum computer}} (\bibinfo {year} {2023}),\ \Eprint
  {https://arxiv.org/abs/2306.11727} {arXiv:2306.11727 [quant-ph]} \BibitemShut
  {NoStop}%
\bibitem [{\citenamefont {Browaeys}\ and\ \citenamefont
  {Lahaye}(2020)}]{browaeys2020-16}%
  \BibitemOpen
  \bibfield  {author} {\bibinfo {author} {\bibfnamefont {A.}~\bibnamefont
  {Browaeys}}\ and\ \bibinfo {author} {\bibfnamefont {T.}~\bibnamefont
  {Lahaye}},\ }\bibfield  {title} {\bibinfo {title} {Many-body physics with
  individually controlled rydberg atoms},\ }\href
  {https://doi.org/10.1038/s41567-019-0733-z} {\bibfield  {journal} {\bibinfo
  {journal} {Nature Physics}\ }\textbf {\bibinfo {volume} {16}},\ \bibinfo
  {pages} {132} (\bibinfo {year} {2020})}\BibitemShut {NoStop}%
\bibitem [{\citenamefont {Labuhn}\ \emph {et~al.}(2014)\citenamefont {Labuhn},
  \citenamefont {Ravets}, \citenamefont {Barredo}, \citenamefont {B{\'e}guin},
  \citenamefont {Nogrette}, \citenamefont {Lahaye},\ and\ \citenamefont
  {Browaeys}}]{labuhn2014-90}%
  \BibitemOpen
  \bibfield  {author} {\bibinfo {author} {\bibfnamefont {H.}~\bibnamefont
  {Labuhn}}, \bibinfo {author} {\bibfnamefont {S.}~\bibnamefont {Ravets}},
  \bibinfo {author} {\bibfnamefont {D.}~\bibnamefont {Barredo}}, \bibinfo
  {author} {\bibfnamefont {L.}~\bibnamefont {B{\'e}guin}}, \bibinfo {author}
  {\bibfnamefont {F.}~\bibnamefont {Nogrette}}, \bibinfo {author}
  {\bibfnamefont {T.}~\bibnamefont {Lahaye}},\ and\ \bibinfo {author}
  {\bibfnamefont {A.}~\bibnamefont {Browaeys}},\ }\bibfield  {title} {\bibinfo
  {title} {Single-atom addressing in microtraps for quantum-state engineering
  using rydberg atoms},\ }\href {https://doi.org/10.1103/PhysRevA.90.023415}
  {\bibfield  {journal} {\bibinfo  {journal} {Phys. Rev. A}\ }\textbf {\bibinfo
  {volume} {90}},\ \bibinfo {pages} {023415} (\bibinfo {year}
  {2014})}\BibitemShut {NoStop}%
\bibitem [{\citenamefont {Ovchinnikov}\ \emph {et~al.}(2003)\citenamefont
  {Ovchinnikov}, \citenamefont {Dmitriev}, \citenamefont {Krivnov},\ and\
  \citenamefont {Cheranovskii}}]{ovchinnikov2003-68}%
  \BibitemOpen
  \bibfield  {author} {\bibinfo {author} {\bibfnamefont {A.~A.}\ \bibnamefont
  {Ovchinnikov}}, \bibinfo {author} {\bibfnamefont {D.~V.}\ \bibnamefont
  {Dmitriev}}, \bibinfo {author} {\bibfnamefont {V.~Y.}\ \bibnamefont
  {Krivnov}},\ and\ \bibinfo {author} {\bibfnamefont {V.~O.}\ \bibnamefont
  {Cheranovskii}},\ }\bibfield  {title} {\bibinfo {title} {Antiferromagnetic
  ising chain in a mixed transverse and longitudinal magnetic field},\ }\href
  {https://doi.org/10.1103/PhysRevB.68.214406} {\bibfield  {journal} {\bibinfo
  {journal} {Phys. Rev. B}\ }\textbf {\bibinfo {volume} {68}},\ \bibinfo
  {pages} {214406} (\bibinfo {year} {2003})}\BibitemShut {NoStop}%
\bibitem [{\citenamefont {Fendley}\ \emph {et~al.}(2004)\citenamefont
  {Fendley}, \citenamefont {Sengupta},\ and\ \citenamefont
  {Sachdev}}]{fendley2004-69}%
  \BibitemOpen
  \bibfield  {author} {\bibinfo {author} {\bibfnamefont {P.}~\bibnamefont
  {Fendley}}, \bibinfo {author} {\bibfnamefont {K.}~\bibnamefont {Sengupta}},\
  and\ \bibinfo {author} {\bibfnamefont {S.}~\bibnamefont {Sachdev}},\
  }\bibfield  {title} {\bibinfo {title} {Competing density-wave orders in a
  one-dimensional hard-boson model},\ }\href
  {https://doi.org/10.1103/PhysRevB.69.075106} {\bibfield  {journal} {\bibinfo
  {journal} {Phys. Rev. B}\ }\textbf {\bibinfo {volume} {69}},\ \bibinfo
  {pages} {075106} (\bibinfo {year} {2004})}\BibitemShut {NoStop}%
\bibitem [{\citenamefont {Samajdar}\ \emph {et~al.}(2020)\citenamefont
  {Samajdar}, \citenamefont {Ho}, \citenamefont {Pichler}, \citenamefont
  {Lukin},\ and\ \citenamefont {Sachdev}}]{samajdar2020-124}%
  \BibitemOpen
  \bibfield  {author} {\bibinfo {author} {\bibfnamefont {R.}~\bibnamefont
  {Samajdar}}, \bibinfo {author} {\bibfnamefont {W.~W.}\ \bibnamefont {Ho}},
  \bibinfo {author} {\bibfnamefont {H.}~\bibnamefont {Pichler}}, \bibinfo
  {author} {\bibfnamefont {M.~D.}\ \bibnamefont {Lukin}},\ and\ \bibinfo
  {author} {\bibfnamefont {S.}~\bibnamefont {Sachdev}},\ }\bibfield  {title}
  {\bibinfo {title} {Complex density wave orders and quantum phase transitions
  in a model of square-lattice rydberg atom arrays},\ }\href
  {https://doi.org/10.1103/PhysRevLett.124.103601} {\bibfield  {journal}
  {\bibinfo  {journal} {Phys. Rev. Lett.}\ }\textbf {\bibinfo {volume} {124}},\
  \bibinfo {pages} {103601} (\bibinfo {year} {2020})}\BibitemShut {NoStop}%
\bibitem [{\citenamefont {Pfeuty}(1970)}]{pfeuty1970-57}%
  \BibitemOpen
  \bibfield  {author} {\bibinfo {author} {\bibfnamefont {P.}~\bibnamefont
  {Pfeuty}},\ }\bibfield  {title} {\bibinfo {title} {The one-dimensional ising
  model with a transverse field},\ }\href
  {https://doi.org/https://doi.org/10.1016/0003-4916(70)90270-8} {\bibfield
  {journal} {\bibinfo  {journal} {Annals of Physics}\ }\textbf {\bibinfo
  {volume} {57}},\ \bibinfo {pages} {79} (\bibinfo {year} {1970})}\BibitemShut
  {NoStop}%
\bibitem [{\citenamefont {Bl{\"o}te}\ and\ \citenamefont
  {Deng}(2002)}]{blote2002-66}%
  \BibitemOpen
  \bibfield  {author} {\bibinfo {author} {\bibfnamefont {H.~W.~J.}\
  \bibnamefont {Bl{\"o}te}}\ and\ \bibinfo {author} {\bibfnamefont
  {Y.}~\bibnamefont {Deng}},\ }\bibfield  {title} {\bibinfo {title} {Cluster
  monte carlo simulation of the transverse ising model},\ }\href
  {https://doi.org/10.1103/PhysRevE.66.066110} {\bibfield  {journal} {\bibinfo
  {journal} {Phys. Rev. E}\ }\textbf {\bibinfo {volume} {66}},\ \bibinfo
  {pages} {066110} (\bibinfo {year} {2002})}\BibitemShut {NoStop}%
\bibitem [{\citenamefont {Koch}\ \emph {et~al.}(2022)\citenamefont {Koch},
  \citenamefont {Boscain}, \citenamefont {Calarco}, \citenamefont {Dirr},
  \citenamefont {Filipp}, \citenamefont {Glaser}, \citenamefont {Kosloff},
  \citenamefont {Montangero}, \citenamefont {Schulte-Herbr{\"u}ggen},
  \citenamefont {Sugny},\ and\ \citenamefont {Wilhelm}}]{koch2022-9}%
  \BibitemOpen
  \bibfield  {author} {\bibinfo {author} {\bibfnamefont {C.~P.}\ \bibnamefont
  {Koch}}, \bibinfo {author} {\bibfnamefont {U.}~\bibnamefont {Boscain}},
  \bibinfo {author} {\bibfnamefont {T.}~\bibnamefont {Calarco}}, \bibinfo
  {author} {\bibfnamefont {G.}~\bibnamefont {Dirr}}, \bibinfo {author}
  {\bibfnamefont {S.}~\bibnamefont {Filipp}}, \bibinfo {author} {\bibfnamefont
  {S.~J.}\ \bibnamefont {Glaser}}, \bibinfo {author} {\bibfnamefont
  {R.}~\bibnamefont {Kosloff}}, \bibinfo {author} {\bibfnamefont
  {S.}~\bibnamefont {Montangero}}, \bibinfo {author} {\bibfnamefont
  {T.}~\bibnamefont {Schulte-Herbr{\"u}ggen}}, \bibinfo {author} {\bibfnamefont
  {D.}~\bibnamefont {Sugny}},\ and\ \bibinfo {author} {\bibfnamefont {F.~K.}\
  \bibnamefont {Wilhelm}},\ }\bibfield  {title} {\bibinfo {title} {Quantum
  optimal control in quantum technologies. strategic report on current status,
  visions and goals for research in europe},\ }\href
  {https://doi.org/10.1140/epjqt/s40507-022-00138-x} {\bibfield  {journal}
  {\bibinfo  {journal} {EPJ Quantum Technology}\ }\textbf {\bibinfo {volume}
  {9}},\ \bibinfo {pages} {19} (\bibinfo {year} {2022})}\BibitemShut {NoStop}%
\bibitem [{\citenamefont {Doria}\ \emph {et~al.}(2011)\citenamefont {Doria},
  \citenamefont {Calarco},\ and\ \citenamefont {Montangero}}]{doria2011-106}%
  \BibitemOpen
  \bibfield  {author} {\bibinfo {author} {\bibfnamefont {P.}~\bibnamefont
  {Doria}}, \bibinfo {author} {\bibfnamefont {T.}~\bibnamefont {Calarco}},\
  and\ \bibinfo {author} {\bibfnamefont {S.}~\bibnamefont {Montangero}},\
  }\bibfield  {title} {\bibinfo {title} {Optimal control technique for
  many-body quantum dynamics},\ }\href
  {https://doi.org/10.1103/PhysRevLett.106.190501} {\bibfield  {journal}
  {\bibinfo  {journal} {Phys. Rev. Lett.}\ }\textbf {\bibinfo {volume} {106}},\
  \bibinfo {pages} {190501} (\bibinfo {year} {2011})}\BibitemShut {NoStop}%
\bibitem [{Note1()}]{Note1}%
  \BibitemOpen
  \bibinfo {note} {The two-spin model remains accurate at the start of this
  ramp, up to $\Omega \approx 0.24\protect \,V$ on the ring, and loses accuracy
  as the transition is approached.}\BibitemShut {Stop}%
\bibitem [{\citenamefont {White}(1992)}]{white1992-69}%
  \BibitemOpen
  \bibfield  {author} {\bibinfo {author} {\bibfnamefont {S.~R.}\ \bibnamefont
  {White}},\ }\bibfield  {title} {\bibinfo {title} {Density matrix formulation
  for quantum renormalization groups},\ }\href
  {https://doi.org/10.1103/PhysRevLett.69.2863} {\bibfield  {journal} {\bibinfo
   {journal} {Phys. Rev. Lett.}\ }\textbf {\bibinfo {volume} {69}},\ \bibinfo
  {pages} {2863} (\bibinfo {year} {1992})}\BibitemShut {NoStop}%
\bibitem [{\citenamefont {Schollwöck}(2011)}]{schollwock2011-326}%
  \BibitemOpen
  \bibfield  {author} {\bibinfo {author} {\bibfnamefont {U.}~\bibnamefont
  {Schollwöck}},\ }\bibfield  {title} {\bibinfo {title} {The density-matrix
  renormalization group in the age of matrix product states},\ }\href
  {https://doi.org/https://doi.org/10.1016/j.aop.2010.09.012} {\bibfield
  {journal} {\bibinfo  {journal} {Annals of Physics}\ }\textbf {\bibinfo
  {volume} {326}},\ \bibinfo {pages} {96} (\bibinfo {year} {2011})},\ \bibinfo
  {note} {january 2011 Special Issue}\BibitemShut {NoStop}%
\bibitem [{\citenamefont {Fishman}\ \emph {et~al.}(2022)\citenamefont
  {Fishman}, \citenamefont {White},\ and\ \citenamefont
  {Stoudenmire}}]{fishman2022-4}%
  \BibitemOpen
  \bibfield  {author} {\bibinfo {author} {\bibfnamefont {M.}~\bibnamefont
  {Fishman}}, \bibinfo {author} {\bibfnamefont {S.}~\bibnamefont {White}},\
  and\ \bibinfo {author} {\bibfnamefont {E.~M.}\ \bibnamefont {Stoudenmire}},\
  }\bibfield  {title} {\bibinfo {title} {The itensor software library for
  tensor network calculations},\ }\href
  {https://doi.org/10.21468/SciPostPhysCodeb.4} {\bibfield  {journal} {\bibinfo
   {journal} {SciPost Phys. Codebases}\ ,\ \bibinfo {pages} {4}} (\bibinfo
  {year} {2022})}\BibitemShut {NoStop}%
\bibitem [{\citenamefont {Binder}(1981{\natexlab{a}})}]{binder1981-43}%
  \BibitemOpen
  \bibfield  {author} {\bibinfo {author} {\bibfnamefont {K.}~\bibnamefont
  {Binder}},\ }\bibfield  {title} {\bibinfo {title} {Finite size scaling
  analysis of ising model block distribution functions},\ }\href
  {https://doi.org/10.1007/BF01293604} {\bibfield  {journal} {\bibinfo
  {journal} {Zeitschrift f{\"u}r Physik B Condensed Matter}\ }\textbf {\bibinfo
  {volume} {43}},\ \bibinfo {pages} {119} (\bibinfo {year}
  {1981}{\natexlab{a}})}\BibitemShut {NoStop}%
\bibitem [{\citenamefont {Binder}(1981{\natexlab{b}})}]{binder1981-47}%
  \BibitemOpen
  \bibfield  {author} {\bibinfo {author} {\bibfnamefont {K.}~\bibnamefont
  {Binder}},\ }\bibfield  {title} {\bibinfo {title} {Critical properties from
  monte carlo coarse graining and renormalization},\ }\href
  {https://doi.org/10.1103/PhysRevLett.47.693} {\bibfield  {journal} {\bibinfo
  {journal} {Phys. Rev. Lett.}\ }\textbf {\bibinfo {volume} {47}},\ \bibinfo
  {pages} {693} (\bibinfo {year} {1981}{\natexlab{b}})}\BibitemShut {NoStop}%
\bibitem [{\citenamefont {Haegeman}\ \emph {et~al.}(2011)\citenamefont
  {Haegeman}, \citenamefont {Cirac}, \citenamefont {Osborne}, \citenamefont
  {Pi{\ifmmode \check{z}\else \v{z}\fi{}}orn}, \citenamefont {Verschelde},\
  and\ \citenamefont {Verstraete}}]{haegeman2011-107}%
  \BibitemOpen
  \bibfield  {author} {\bibinfo {author} {\bibfnamefont {J.}~\bibnamefont
  {Haegeman}}, \bibinfo {author} {\bibfnamefont {J.~I.}\ \bibnamefont {Cirac}},
  \bibinfo {author} {\bibfnamefont {T.~J.}\ \bibnamefont {Osborne}}, \bibinfo
  {author} {\bibfnamefont {I.}~\bibnamefont {Pi{\ifmmode \check{z}\else
  \v{z}\fi{}}orn}}, \bibinfo {author} {\bibfnamefont {H.}~\bibnamefont
  {Verschelde}},\ and\ \bibinfo {author} {\bibfnamefont {F.}~\bibnamefont
  {Verstraete}},\ }\bibfield  {title} {\bibinfo {title} {Time-dependent
  variational principle for quantum lattices},\ }\href
  {https://doi.org/10.1103/PhysRevLett.107.070601} {\bibfield  {journal}
  {\bibinfo  {journal} {Phys. Rev. Lett.}\ }\textbf {\bibinfo {volume} {107}},\
  \bibinfo {pages} {070601} (\bibinfo {year} {2011})}\BibitemShut {NoStop}%
\bibitem [{\citenamefont {Haegeman}\ \emph {et~al.}(2016)\citenamefont
  {Haegeman}, \citenamefont {Lubich}, \citenamefont {Oseledets}, \citenamefont
  {Vandereycken},\ and\ \citenamefont {Verstraete}}]{haegeman2016-94}%
  \BibitemOpen
  \bibfield  {author} {\bibinfo {author} {\bibfnamefont {J.}~\bibnamefont
  {Haegeman}}, \bibinfo {author} {\bibfnamefont {C.}~\bibnamefont {Lubich}},
  \bibinfo {author} {\bibfnamefont {I.}~\bibnamefont {Oseledets}}, \bibinfo
  {author} {\bibfnamefont {B.}~\bibnamefont {Vandereycken}},\ and\ \bibinfo
  {author} {\bibfnamefont {F.}~\bibnamefont {Verstraete}},\ }\bibfield  {title}
  {\bibinfo {title} {Unifying time evolution and optimization with matrix
  product states},\ }\href {https://doi.org/10.1103/PhysRevB.94.165116}
  {\bibfield  {journal} {\bibinfo  {journal} {Phys. Rev. B}\ }\textbf {\bibinfo
  {volume} {94}},\ \bibinfo {pages} {165116} (\bibinfo {year}
  {2016})}\BibitemShut {NoStop}%
\bibitem [{\citenamefont {Calabrese}\ \emph {et~al.}(2011)\citenamefont
  {Calabrese}, \citenamefont {Essler},\ and\ \citenamefont
  {Fagotti}}]{calabrese2011-106}%
  \BibitemOpen
  \bibfield  {author} {\bibinfo {author} {\bibfnamefont {P.}~\bibnamefont
  {Calabrese}}, \bibinfo {author} {\bibfnamefont {F.~H.~L.}\ \bibnamefont
  {Essler}},\ and\ \bibinfo {author} {\bibfnamefont {M.}~\bibnamefont
  {Fagotti}},\ }\bibfield  {title} {\bibinfo {title} {Quantum quench in the
  transverse-field ising chain},\ }\href
  {https://doi.org/10.1103/PhysRevLett.106.227203} {\bibfield  {journal}
  {\bibinfo  {journal} {Phys. Rev. Lett.}\ }\textbf {\bibinfo {volume} {106}},\
  \bibinfo {pages} {227203} (\bibinfo {year} {2011})}\BibitemShut {NoStop}%
\bibitem [{\citenamefont {Heyl}\ \emph {et~al.}(2013)\citenamefont {Heyl},
  \citenamefont {Polkovnikov},\ and\ \citenamefont {Kehrein}}]{heyl2013-110}%
  \BibitemOpen
  \bibfield  {author} {\bibinfo {author} {\bibfnamefont {M.}~\bibnamefont
  {Heyl}}, \bibinfo {author} {\bibfnamefont {A.}~\bibnamefont {Polkovnikov}},\
  and\ \bibinfo {author} {\bibfnamefont {S.}~\bibnamefont {Kehrein}},\
  }\bibfield  {title} {\bibinfo {title} {Dynamical quantum phase transitions in
  the transverse-field ising model},\ }\href
  {https://doi.org/10.1103/PhysRevLett.110.135704} {\bibfield  {journal}
  {\bibinfo  {journal} {Phys. Rev. Lett.}\ }\textbf {\bibinfo {volume} {110}},\
  \bibinfo {pages} {135704} (\bibinfo {year} {2013})}\BibitemShut {NoStop}%
\bibitem [{\citenamefont {Lagnese}\ \emph {et~al.}(2021)\citenamefont
  {Lagnese}, \citenamefont {Surace}, \citenamefont {Kormos},\ and\
  \citenamefont {Calabrese}}]{Lagnese2021-104}%
  \BibitemOpen
  \bibfield  {author} {\bibinfo {author} {\bibfnamefont {G.}~\bibnamefont
  {Lagnese}}, \bibinfo {author} {\bibfnamefont {F.~M.}\ \bibnamefont {Surace}},
  \bibinfo {author} {\bibfnamefont {M.}~\bibnamefont {Kormos}},\ and\ \bibinfo
  {author} {\bibfnamefont {P.}~\bibnamefont {Calabrese}},\ }\bibfield  {title}
  {\bibinfo {title} {False vacuum decay in quantum spin chains},\ }\href
  {https://doi.org/10.1103/PhysRevB.104.L201106} {\bibfield  {journal}
  {\bibinfo  {journal} {Phys. Rev. B}\ }\textbf {\bibinfo {volume} {104}},\
  \bibinfo {pages} {L201106} (\bibinfo {year} {2021})}\BibitemShut {NoStop}%
\bibitem [{\citenamefont {Darbha}\ \emph {et~al.}(2024)\citenamefont {Darbha},
  \citenamefont {Kornja{\ifmmode \check{c}\else \v{c}\fi{}}a}, \citenamefont
  {Liu}, \citenamefont {Balewski}, \citenamefont {Hirsbrunner}, \citenamefont
  {Lopes}, \citenamefont {Wang}, \citenamefont {Van~Beeumen}, \citenamefont
  {Camps},\ and\ \citenamefont {Klymko}}]{darbha2024-110}%
  \BibitemOpen
  \bibfield  {author} {\bibinfo {author} {\bibfnamefont {S.}~\bibnamefont
  {Darbha}}, \bibinfo {author} {\bibfnamefont {M.}~\bibnamefont
  {Kornja{\ifmmode \check{c}\else \v{c}\fi{}}a}}, \bibinfo {author}
  {\bibfnamefont {F.}~\bibnamefont {Liu}}, \bibinfo {author} {\bibfnamefont
  {J.}~\bibnamefont {Balewski}}, \bibinfo {author} {\bibfnamefont {M.~R.}\
  \bibnamefont {Hirsbrunner}}, \bibinfo {author} {\bibfnamefont {P.~L.~S.}\
  \bibnamefont {Lopes}}, \bibinfo {author} {\bibfnamefont {S.-T.}\ \bibnamefont
  {Wang}}, \bibinfo {author} {\bibfnamefont {R.}~\bibnamefont {Van~Beeumen}},
  \bibinfo {author} {\bibfnamefont {D.}~\bibnamefont {Camps}},\ and\ \bibinfo
  {author} {\bibfnamefont {K.}~\bibnamefont {Klymko}},\ }\bibfield  {title}
  {\bibinfo {title} {False vacuum decay and nucleation dynamics in neutral atom
  systems},\ }\href {https://doi.org/10.1103/PhysRevB.110.155103} {\bibfield
  {journal} {\bibinfo  {journal} {Phys. Rev. B}\ }\textbf {\bibinfo {volume}
  {110}},\ \bibinfo {pages} {155103} (\bibinfo {year} {2024})}\BibitemShut
  {NoStop}%
\bibitem [{\citenamefont {Vodeb}\ \emph {et~al.}(2025)\citenamefont {Vodeb},
  \citenamefont {Desaules}, \citenamefont {Hallam}, \citenamefont {Rava},
  \citenamefont {Humar}, \citenamefont {Willsch}, \citenamefont {Jin},
  \citenamefont {Willsch}, \citenamefont {Michielsen},\ and\ \citenamefont
  {Papi{\'{c}}}}]{vodeb2025-21}%
  \BibitemOpen
  \bibfield  {author} {\bibinfo {author} {\bibfnamefont {J.}~\bibnamefont
  {Vodeb}}, \bibinfo {author} {\bibfnamefont {J.-Y.}\ \bibnamefont {Desaules}},
  \bibinfo {author} {\bibfnamefont {A.}~\bibnamefont {Hallam}}, \bibinfo
  {author} {\bibfnamefont {A.}~\bibnamefont {Rava}}, \bibinfo {author}
  {\bibfnamefont {G.}~\bibnamefont {Humar}}, \bibinfo {author} {\bibfnamefont
  {D.}~\bibnamefont {Willsch}}, \bibinfo {author} {\bibfnamefont
  {F.}~\bibnamefont {Jin}}, \bibinfo {author} {\bibfnamefont {M.}~\bibnamefont
  {Willsch}}, \bibinfo {author} {\bibfnamefont {K.}~\bibnamefont
  {Michielsen}},\ and\ \bibinfo {author} {\bibfnamefont {Z.}~\bibnamefont
  {Papi{\'{c}}}},\ }\bibfield  {title} {\bibinfo {title} {Stirring the false
  vacuum via interacting quantized bubbles on a 5,564-qubit quantum annealer},\
  }\href {https://doi.org/10.1038/s41567-024-02765-w} {\bibfield  {journal}
  {\bibinfo  {journal} {Nature Physics}\ }\textbf {\bibinfo {volume} {21}},\
  \bibinfo {pages} {386} (\bibinfo {year} {2025})}\BibitemShut {NoStop}%
\bibitem [{\citenamefont {Pavešić}\ \emph {et~al.}(2026)\citenamefont
  {Pavešić}, \citenamefont {Moss},\ and\ \citenamefont
  {Montangero}}]{pavesic2026_7}%
  \BibitemOpen
  \bibfield  {author} {\bibinfo {author} {\bibfnamefont {L.}~\bibnamefont
  {Pavešić}}, \bibinfo {author} {\bibfnamefont {I.~G.}\ \bibnamefont
  {Moss}},\ and\ \bibinfo {author} {\bibfnamefont {S.}~\bibnamefont
  {Montangero}},\ }\href {https://arxiv.org/abs/2607.01994} {\bibinfo {title}
  {False vacuum decay in a two-dimensional quantum spin system}} (\bibinfo
  {year} {2026}),\ \Eprint {https://arxiv.org/abs/2607.01994} {arXiv:2607.01994
  [quant-ph]} \BibitemShut {NoStop}%
\bibitem [{\citenamefont {Balducci}\ \emph {et~al.}(2022)\citenamefont
  {Balducci}, \citenamefont {Gambassi}, \citenamefont {Lerose}, \citenamefont
  {Scardicchio},\ and\ \citenamefont {Vanoni}}]{balducci2022-129}%
  \BibitemOpen
  \bibfield  {author} {\bibinfo {author} {\bibfnamefont {F.}~\bibnamefont
  {Balducci}}, \bibinfo {author} {\bibfnamefont {A.}~\bibnamefont {Gambassi}},
  \bibinfo {author} {\bibfnamefont {A.}~\bibnamefont {Lerose}}, \bibinfo
  {author} {\bibfnamefont {A.}~\bibnamefont {Scardicchio}},\ and\ \bibinfo
  {author} {\bibfnamefont {C.}~\bibnamefont {Vanoni}},\ }\bibfield  {title}
  {\bibinfo {title} {Localization and melting of interfaces in the
  two-dimensional quantum ising model},\ }\href
  {https://doi.org/10.1103/PhysRevLett.129.120601} {\bibfield  {journal}
  {\bibinfo  {journal} {Phys. Rev. Lett.}\ }\textbf {\bibinfo {volume} {129}},\
  \bibinfo {pages} {120601} (\bibinfo {year} {2022})}\BibitemShut {NoStop}%
\bibitem [{\citenamefont {Balducci}\ \emph {et~al.}(2023)\citenamefont
  {Balducci}, \citenamefont {Gambassi}, \citenamefont {Lerose}, \citenamefont
  {Scardicchio},\ and\ \citenamefont {Vanoni}}]{Balducci2023-107}%
  \BibitemOpen
  \bibfield  {author} {\bibinfo {author} {\bibfnamefont {F.}~\bibnamefont
  {Balducci}}, \bibinfo {author} {\bibfnamefont {A.}~\bibnamefont {Gambassi}},
  \bibinfo {author} {\bibfnamefont {A.}~\bibnamefont {Lerose}}, \bibinfo
  {author} {\bibfnamefont {A.}~\bibnamefont {Scardicchio}},\ and\ \bibinfo
  {author} {\bibfnamefont {C.}~\bibnamefont {Vanoni}},\ }\bibfield  {title}
  {\bibinfo {title} {Interface dynamics in the two-dimensional quantum ising
  model},\ }\href {https://doi.org/10.1103/PhysRevB.107.024306} {\bibfield
  {journal} {\bibinfo  {journal} {Phys. Rev. B}\ }\textbf {\bibinfo {volume}
  {107}},\ \bibinfo {pages} {024306} (\bibinfo {year} {2023})}\BibitemShut
  {NoStop}%
\bibitem [{\citenamefont {Pave{\ifmmode \check{s}\else \v{s}\fi{}}i{\ifmmode
  \acute{c}\else \'{c}\fi{}}}\ \emph {et~al.}(2025)\citenamefont {Pave{\ifmmode
  \check{s}\else \v{s}\fi{}}i{\ifmmode \acute{c}\else \'{c}\fi{}}},
  \citenamefont {Jaschke},\ and\ \citenamefont {Montangero}}]{pavesic2025-111}%
  \BibitemOpen
  \bibfield  {author} {\bibinfo {author} {\bibfnamefont {L.}~\bibnamefont
  {Pave{\ifmmode \check{s}\else \v{s}\fi{}}i{\ifmmode \acute{c}\else
  \'{c}\fi{}}}}, \bibinfo {author} {\bibfnamefont {D.}~\bibnamefont
  {Jaschke}},\ and\ \bibinfo {author} {\bibfnamefont {S.}~\bibnamefont
  {Montangero}},\ }\bibfield  {title} {\bibinfo {title} {Constrained dynamics
  and confinement in the two-dimensional quantum ising model},\ }\href
  {https://doi.org/10.1103/PhysRevB.111.L140305} {\bibfield  {journal}
  {\bibinfo  {journal} {Phys. Rev. B}\ }\textbf {\bibinfo {volume} {111}},\
  \bibinfo {pages} {L140305} (\bibinfo {year} {2025})}\BibitemShut {NoStop}%
\bibitem [{\citenamefont {Krinitsin}\ \emph {et~al.}(2025)\citenamefont
  {Krinitsin}, \citenamefont {Tausendpfund}, \citenamefont {Rizzi},
  \citenamefont {Heyl},\ and\ \citenamefont {Schmitt}}]{krinitsin2025-134}%
  \BibitemOpen
  \bibfield  {author} {\bibinfo {author} {\bibfnamefont {W.}~\bibnamefont
  {Krinitsin}}, \bibinfo {author} {\bibfnamefont {N.}~\bibnamefont
  {Tausendpfund}}, \bibinfo {author} {\bibfnamefont {M.}~\bibnamefont {Rizzi}},
  \bibinfo {author} {\bibfnamefont {M.}~\bibnamefont {Heyl}},\ and\ \bibinfo
  {author} {\bibfnamefont {M.}~\bibnamefont {Schmitt}},\ }\bibfield  {title}
  {\bibinfo {title} {Roughening dynamics of interfaces in the two-dimensional
  quantum ising model},\ }\href {https://doi.org/10.1103/9bsk-x9rw} {\bibfield
  {journal} {\bibinfo  {journal} {Phys. Rev. Lett.}\ }\textbf {\bibinfo
  {volume} {134}},\ \bibinfo {pages} {240402} (\bibinfo {year}
  {2025})}\BibitemShut {NoStop}%
\bibitem [{\citenamefont {Di~Marcantonio}\ \emph {et~al.}(2026)\citenamefont
  {Di~Marcantonio}, \citenamefont {Pradhan}, \citenamefont {Vallecorsa},
  \citenamefont {Ba{\~{n}}uls},\ and\ \citenamefont
  {Rico~Ortega}}]{diMarcantonio2026-9}%
  \BibitemOpen
  \bibfield  {author} {\bibinfo {author} {\bibfnamefont {F.}~\bibnamefont
  {Di~Marcantonio}}, \bibinfo {author} {\bibfnamefont {S.}~\bibnamefont
  {Pradhan}}, \bibinfo {author} {\bibfnamefont {S.}~\bibnamefont {Vallecorsa}},
  \bibinfo {author} {\bibfnamefont {M.~C.}\ \bibnamefont {Ba{\~{n}}uls}},\ and\
  \bibinfo {author} {\bibfnamefont {E.}~\bibnamefont {Rico~Ortega}},\
  }\bibfield  {title} {\bibinfo {title} {Roughening and dynamics of an electric
  flux string in a (2+1)d lattice gauge theory},\ }\href
  {https://doi.org/10.1038/s42005-026-02659-8} {\bibfield  {journal} {\bibinfo
  {journal} {Communications Physics}\ }\textbf {\bibinfo {volume} {9}},\
  \bibinfo {pages} {171} (\bibinfo {year} {2026})}\BibitemShut {NoStop}%
\end{thebibliography}%

\begin{center}
\textbf{End Matter}
\end{center}

\begin{figure}
    \centering
    \includegraphics[width=\linewidth]{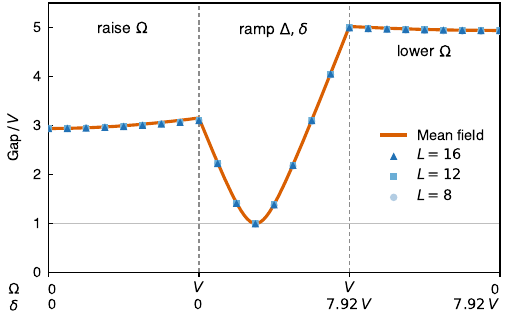}
    \caption{\textbf{Gap along the detour pulse.}
Exact gap of rings with $L=8$, $12$ and $16$ (symbols) and smallest single-atom flip energy of the mean-field Hamiltonian~\eqref{eq:mf} for $L=16$ (line).
The horizontal axis follows the three stages of the pulse.
Within each stage it is linear in the ramped parameter, $\Omega$ in stages 1 and 3 and $\delta$ in stage 2.
All sizes use the $L=16$ waveform.
The gray line marks $V$.}
    \label{fig:gap}
\end{figure}

\textit{Appendix A: Gap along the detour pulse}---Figure~\ref{fig:gap} shows the excitation gap along the three stages of the detour pulse.
We compare the exact gap of rings with $L=8$, $12$ and $16$ with that of the mean-field Hamiltonian~\eqref{eq:mf}, in which flipping atom $i$ costs $E_i=\sqrt{\Omega^2+(\Delta_i^{\rm eff})^2}$.
The mean-field gap is the smallest $E_i$.
Its minimum lies in stage 2, where the atoms of sublattice $B$ pass through resonance and $E_B=\Omega=V$.
For comparison, the exact minimum is $0.995\,V$ for $L=16$.
This confirms our argument in the main text: the lowest excitations of the detour are local flips, and the gap is set by a single atom in its effective field.

\begin{figure}
    \centering
    \includegraphics[width=\linewidth]{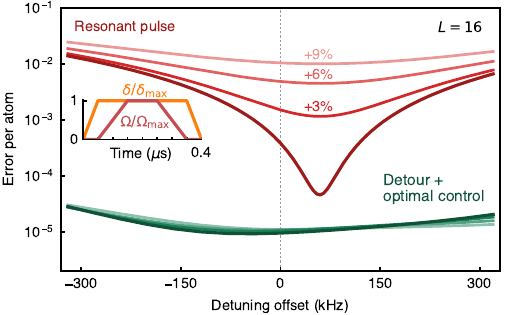}
    \caption{\textbf{Robustness of the detour pulse.}
N\'eel error per atom, $1-|\langle\text{N\'eel}|\Psi\rangle|^{2/L}$, after the detour pulse (green) and after a resonant pulse (red) on the $L=16$ ring, against an offset of the global detuning.
From dark to light, the Rabi frequency has a relative error of $0$, $3\%$, $6\%$ and $9\%$.
Inset: the resonant pulse, a $\pi$ pulse on sublattice $B$ while sublattice $A$ is pinned by the local detuning $\delta$.}
    \label{fig:robust}
\end{figure}

\textit{Appendix B: Robustness}---The N\'eel state can also be prepared by a resonant $\pi$ pulse on sublattice $B$ while sublattice $A$ is pinned by the local detuning.
We compare the two schemes on the $L=16$ ring by exact simulation.
The resonant pulse has the same $\Omega_{\max}$ and the same maximal local detuning as the detour pulse and takes $0.40\,\mu$s [inset of Fig.~\ref{fig:robust}].
Figure~\ref{fig:robust} shows the N\'eel error per atom when the global detuning is shifted by an offset and the Rabi frequency has a relative error of up to $9\%$.
For the detour pulse, the error is about $10^{-5}$ without control errors and stays below $3.0\times10^{-5}$ over the whole range.
In contrast, the resonant pulse has its smallest error, $4.6\times10^{-5}$, only at an offset of $60\,$kHz, which compensates the interaction between the excited atoms.
Its error is $3.8\times10^{-4}$ at zero offset and at least $1.2\times10^{-3}$ for a Rabi error of $3\%$.
Unlike the resonant pulse, the detour pulse does not depend on a fixed pulse area, since the $B$ atoms are transferred by a detuning ramp.

\begin{figure}
    \centering
    \includegraphics[width=\linewidth]{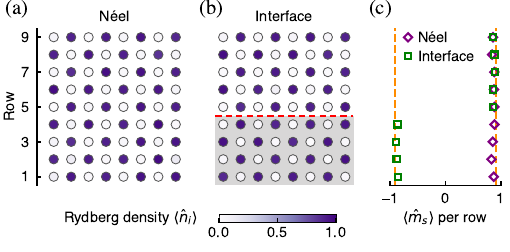}
    \caption{\textbf{N\'eel state and interface on a square array.}
(a) Rydberg density $\langle\hat n_i\rangle$ on the $8\times9$ array after the detour pulse with the checkerboard pattern.
(b) Same with the pattern shifted by one site in the lower four rows (shaded).
This prepares two N\'eel domains separated by an interface (red dashed line).
(c) Staggered magnetization $\langle\hat m_s\rangle$ of each row for the states of panels (a) and (b), with the sublattice signs of panel (a).
Orange lines show the ideal state with SPAM errors only.
Only shots with a fully loaded array are used.
The $95\%$ confidence intervals from $1000$ bootstrap resamples are smaller than the symbols.}
     \label{fig:2D}
\end{figure}

\textit{Appendix C: Square arrays}---The detour pulse applies to 2D lattices as well.
We demonstrate it on an $8\times9$ square array with open boundaries and $a=9.40\,\mu$m, which gives $V=\Omega_{\max}/2$.
Sublattices $A$ and $B$ form the checkerboard pattern.
The pulse has the same three stages as in 1D.
For simplicity, all atoms receive the same pulse although the atoms at the edges and corners have fewer neighbors.
Figure~\ref{fig:2D}(a) shows the resulting Rydberg density for the checkerboard N\'eel state.

The prepared pattern is set by $\alpha_i$ alone.
In Fig.~\ref{fig:2D}(b) we shift $\alpha_i$ by one site in the lower four rows.
The same waveform then prepares two N\'eel domains with an interface between them.
Figure~\ref{fig:2D}(c) compares the staggered magnetization of each row for the two states.
With the interface, it changes sign between rows 4 and 5 and keeps its magnitude on both sides.

\end{document}